\documentclass[aps,prl,reprint,twocolumn,floatfix,groupedaddress,superscriptaddress]{revtex4-2}
\usepackage{pstricks,graphicx,amsmath,bm, bbm,mathrsfs,amssymb,psfrag,pifont,times,mathptmx}
\usepackage[utf8]{inputenc}
\usepackage{hyperref}
\usepackage[english]{babel}
\usepackage{color}
\usepackage{ulem}
\usepackage{siunitx}
\usepackage{mathtools}
\usepackage{comment} 

\DeclareMathOperator{\Tr}{Tr}

\def\case{{\rm k}}
\def\Rabi{{\rm Rabi}}
\def\CD{{\rm CD}}
\def\SB{{\rm SB}}
\def\GP{{\rm GP}}
\def\EB{{\rm EB}}
\def\BM{{\rm BM}}
\def\bmsigma{\boldsymbol\sigma}
\def\cat{{\psi_{\rm cat}}}
\def\W0{W_{\rm cat}^{(-)}}
\def\V0{{\cal V}_{\rm cat}^{(-)}}
\def\Ceff{C_{\rm eff}}
\def\etaesc{\eta_{\rm esc}}
\def\etasq{\eta_{\rm sq}}
\def\sP{{\rm sP}}

\begin{document}
\title{Nonlocal hybrid Rabi gate via photonic connections}
\author{Michele N.~Notarnicola}
\email{michelenicola.notarnicola@upol.cz}
\affiliation{Department of Optics, Palack\'y University,
17. Listopadu 12, 779 00 Olomouc (Czech Republic) }

\author{Radim Filip}
\email{filip@optics.upol.cz}
\affiliation{Department of Optics, Palack\'y University,
17. Listopadu 12, 779 00 Olomouc (Czech Republic) }

\date{\today}
\begin{abstract}
Nonlocal quantum gates, coupling remote quantum systems via photonic connections, are required for distributed quantum computing. Simultaneously, Rabi gates are essential for the discrete variable (DV), continuous-variable (CV) and hybrid DV-CV quantum technology.
We propose feasible protocols to implement a crucial nonlocal Rabi gate between two distant users who share a quantum channel assisted by classical communication. The protocols combine the newly proposed cavity-QED-based conditional displacement (CD) operation, implementing Rabi-type interaction between a cavity-trapped atom and a traveling optical pulse, being then transmitted through the quantum channel, with CV quantum nondemolition (QND) coupling between light and other matter platforms. The resulting operation effectively synthesizes a CD gate at a distance between two different platforms connected by photons. To test it, we verify efficient remote preparation of quantum superposition states on both the DV and CV subsystems by quantum measurements, as well as remote creation of Wigner negativity that can resist up to $\ge 3$ dB channel losses. 
The proposed schemes provide a key concept for the realization of local hybrid quantum networks between single DV atomic and solid state emitters or, more generally, qubits coupled or transduced to light, and different CV systems, including mechanical oscillators and atomic ensembles.
\end{abstract}
\maketitle

Quantum networks provide essential tools for quantum information processing \cite{Guo2020, Djordjevic2022, Mahmoud2025, Zheng2026, Alushi2026}, for which optical continuous-variable (CV) platforms represent a promising choice thanks to large information capacity and scalability over many modes \cite{Yokoyama2013, Larsen2019, WeakField}. Still, CV platforms must be interconnected to discrete-variable (DV) systems, as their inherently weak optical nonlinearity make it challenging to synthesize universal non-Gaussian gates needed for quantum computation \cite{Marek2018, Hillmann2020}.
Hybrid DV-CV systems, that jointly couple qubits and linear harmonic oscillators, offer a practical solution to circumvent this bottleneck, enabling universal control of oscillators by using qubits as CV control units \cite{Boddeda2016, Park2017, Park2018, Vaneecloo2022, Keller2026}. Simultaneously, they can realize qubit-qubit coupling mediated by CV modes \cite{Spiller2006, Proctor2016, Welte2018, Burkard2019, Stolz2022, Dijkema2025} and provide hybrid quantum information processing \cite{vanLoock2011, Ritter2012, Kreis2012, Andersen2015, Ralph2, Jeong2020, Jeong2024, LeeRev2026}. 

A key resource for the synthesis of arbitary nonlinear optical operations is provided by Rabi gates $U_\Rabi^{(j,\phi)}=e^{-i \alpha  \bmsigma_{\! j} x_\phi}$ \cite{Park2024}, where $\bmsigma_{\! j}$, $j={\rm x,y,z}$, and $x_\theta=\cos \phi x + \sin\phi \, p$ are the qubit Pauli matrices and the oscillator quadrature operators, with $[\bmsigma_{\! j},\bmsigma_{\! k}]=2i \epsilon_{jkl} \bmsigma_{\! l}$ and $[x,p]=2i$  \cite{MyThesis}.
Such gates have been experimentally demonstrated over diverse stationary CV platforms, e.g. trapped ions \cite{Ions1,Ions2,Ions3,Ions4} and circuit quantum electrodynamics (QED) \cite{Circuit1,Circuit2,Circuit3, Circuit4}. Optical Rabi gates are achievable in cavity QED systems by a sequence of two dispersive gates \cite{Rempe2016,Rempe2019, Labarca2025, Lee2026, Hegels2026} alternated with optical displacement, that need double reflection to a $\Lambda$-atom cavity. More recently, a direct implementation has been proposed in \cite{Aoki2026}, where the gate is realized by single reflection to a double-$\Lambda$-atom cavity, implementing the conditional displacement ($\CD$):
\begin{align}\label{eq:TargetGate}
\CD(\alpha)= D(\bmsigma_{\!\rm x} \alpha) = e^{\bmsigma_{\!\rm x} \left(\alpha a^\dagger-\alpha^* a \right)} \, ,
\end{align}
$a=(x+i p)/2$, $[a,a^\dagger]=1$, that for $\alpha\ge0$ reduces to $\CD(\alpha)=e^{-i\alpha \bmsigma_{\! \rm x}  p}=U_\Rabi^{({\rm x}, \pi/2)}$. The whole family $\{U_\Rabi^{(j,\phi)}\}_{j,\phi}$ might be then reconstructed by local rotations on both the qubit and optical sides, while coupling strength can be increased by linear pre- and post-  optical amplification. Gate~(\ref{eq:TargetGate}) enables qubit-controlled optical displacement, essential for generation of the quantum non-Gaussian (QNG) states needed for quantum error correction, e.g. cat \cite{Aoki2025, NotarnicolaCat} and Gottesman-Kitaev-Preskill (GKP) \cite{Ulrik2022}. Similarly, a pair of $\CD$ gates also allows for DV-DV entanglement through CV modes \cite{Ladd2006, Tiarks2019, Multipartite, Abadillo2021,Diringer, Raniwala2026}.

The cavity QED scheme \cite{Aoki2026} makes the CD gate applicable for the first time to traveling light pulses, rendering it crucial for distributed quantum computing \cite{Cirac1999, Liang2007, Monroe2014, Li2024, Hartung2024, Magro2026}, where nonlocal quantum gates are necessary to connect different network nodes located at a distance \cite{Gottesman1999, Eisert2000, Paternostro2003, Filip2004, Filip2005, RemoteTeleportation, Welte2021}. Such gates, already proposed for DV \cite{Daiss2021, Liu2024, Iuliano2026} and CV \cite{Notarnicola2026} systems, allow two distant users, Alice ($A$) and Bob ($B$), sharing a quantum channel and a classical communication (CC) link, to effectively implement a joint unitary operation by exchanging an ancillary system, the mediator ($M$), through the channel. 
The newly available atom-light gate~(\ref{eq:TargetGate}) opens up the possibility for remote DV-CV gates, unlocking remote control of qubits/oscillators.

\begin{figure*}
\includegraphics[width=0.99\linewidth]{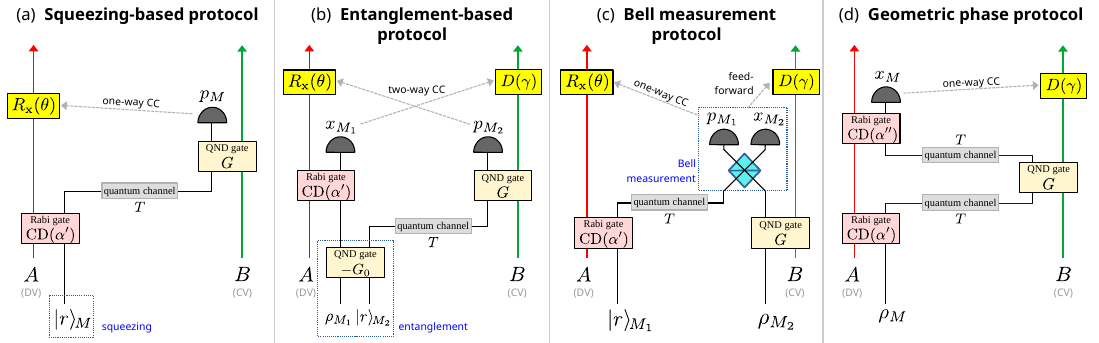}
\caption{Different topologies for nonlocal implementation of Rabi gate $\CD(\alpha)$ between remote DV (red lines) and CV (green lines) systems using optical interconnection. The CV system can describe different bosonic platforms, e.g. optical pulses, mechanical modes or atomic ensembles.
(a) Squeezing-based ($\SB$) protocol: it is the minimal resource scheme, based on single transmission of a pure-squeezed mediator through quantum channel of transmissivity $T$, assisted by one-way classical communication (CC). (b) Entanglement-based ($\EB$) protocol: it exploits pre-shared entanglement, being useful in distillation protocols, at the cost of two-way CC. (c) Bell measurement ($\BM$) protocol: it realizes online entanglement generation via CV Bell measurement and one-way CC and feed-forward, with advantageous possibility of locally pre-storing states on both $A$ and $B$ sides, which can be used thereafter for either local and nonlocal computation. The $\EB$ ($\BM$) scheme is equivalent to the $\SB$ in the large anti-squeezing limit $\langle p_{M_{1(2)}}^2\rangle \to 0$ \cite{SuppMat}. (d) Geometric phase ($\GP$) protocol: it provides the most robust scheme, enabling nonlocal gates independent of the mediator anti-squeezing noise $\langle p_M^2\rangle$ for ideal $\CD$ coupling. It thus relaxes the pure-squeezing requirement of $\SB$ at the costs of double channel use (in blue), each of which of transmissivity $T$, and two gates at $A$ side. In all cases, the conditional rotations (displacements) used for the gates can be also obtained by $\CD$ (QND) interactions with classical coherent light controlled by the measured results. Homodynes are assumed ideal, as one can use online pre-amplification to compensate for low detection quantum efficiency and electronic noise \cite{Leonhardt1994}.
}\label{fig:01-Protocols}
\end{figure*}

In this Letter we propose feasible protocols to implement a {\it deterministic} Rabi gate at a distance, where Alice (DV system) and Bob (CV system) wish to implement a nonlocal version of $\CD(\alpha)$, $\alpha\ge 0$, with minimal resources. Our proposal involves combination of local hybrid $\CD$ interaction and CV (Gaussian) quantum nondemolition (QND) gate $U_{AB}(G)=e^{-i G \, x_A p_B/2}$ of gain $G\in \mathbb{R}$, and exploits optical mediators with deterministic quantum tools: squeezing [Fig.~\ref{fig:01-Protocols}(a)], CV entanglement [Fig.~\ref{fig:01-Protocols}(b)], CV Bell measurement [Fig.~\ref{fig:01-Protocols}(c)], and geometric phase effect by sequential $\CD$ gates [Fig.~\ref{fig:01-Protocols}(d)]. 
We evaluate the gate performance for high-quality cavity setup and low-loss optical connections, being crucial requirements for efficient nonlocal quantum processing.
The use of QND coupling, directly available in quantum optomechanics and atomic ensembles \cite{Manukhova2020, Thomas2021, Manukhova2022, Manukhova2024} and also tested in a measurement-induced all-optical setup \cite{Yokoyama2014, Shiozawa2018}, makes the resulting hybrid gate accessible for a wide range of CV platforms.


{\it Protocols for distributed Rabi gates.---} We start presenting the squeezing-based ($\SB$) protocol of Fig.~\ref{fig:01-Protocols}(a), where a pure-squeezed optical mediator $M$, $|r\rangle_M=S(r)|0\rangle_M$, is coupled to qubit $A$ by $\CD(\alpha')$ and then sent through a pure-loss quantum channel of transmissivity $0\le T\le 1$ to system $B$ (CV), who implements QND $U_{MB}(G)$, $G\ge0$. The $\CD$ amplitude is chosen as $\alpha'=\alpha/G \sqrt{T}\ge0$. Thereafter, we homodyne quadrature $p_M$ and classically communicate the outcome $\bar{p}$ to $A$, who applies the conditional rotation $R_{ \rm x}(\theta)=e^{-i \theta \bmsigma_{\! \rm x}/2}$, $\theta=-2\alpha \bar{p}/G$. This scheme also admits alternative versions employing two squeezed mediators $M_{1(2)}$, the entanglement-based $(\EB)$ [Fig.~\ref{fig:01-Protocols}(b)] and Bell measurement $(\BM)$ [Fig.~\ref{fig:01-Protocols}(c)] protocols, presented in \cite{SuppMat}, and equivalent to $\SB$ in the large anti-squeezing limits $\langle p_{M_{1(2)}}^2\rangle \to 0$, respectively.
Conversely, the $\GP$ protocol, inspired on the quantum geometric phase effect \cite{Circuit1, Kupcik2015}, lifts the requirement of a pure-squeezed mediator at the cost of a double channel use. We couple qubit $A$ to a (possibly mixed) $x_M$-squeezed state $\rho_M$ by $\CD(\alpha')$, $\alpha'=\sqrt{T}\alpha/G\ge0$, transmit $M \to B$, implement QND $U_{MB}(G)$, $G\ge0$, and finally send $M\to A$ back through the channel with same $T$. $A$ then performs a second hybrid gate $\CD(\alpha'')$, $\alpha''=-\alpha/G\sqrt{T} \le 0$, measures $x_M$, and communicates the outcome $\bar{x}$ to $B$, who performs the conditional displacement $D(\gamma)$, $\gamma=-G \sqrt{T} \bar{x}/2(1+T)\le 0$. The interplay between Rabi and QND gates activates geometric phase trick in the mediator phase space and makes $\GP$ independent of the anti-squeezed quadrature $p_M$ regardless of the value of $T$ \cite{SuppMat}, justifying the sufficiency of a mixed $\rho_M$. 

In both cases $\case=\SB,\GP$, the overall transformation for $A,B$ in the Heisenberg picture is derived in \cite{SuppMat} as:
\begin{align}\label{eq:NonLocalGate}
\begin{cases}
\bmsigma_{\! \rm x}'=\bmsigma_{\! \rm x} \,, \qquad \bmsigma_{\pm}'= \bmsigma_{\pm} e^{2i \alpha \left( p_B + {\cal N}_p^{(\case)} \right) } \, , \\
x_B'=x_B+2\bmsigma_{\! \rm x} \alpha + {\cal N}_x^{(\case)} \,, \qquad p_B'=p_B \, ,
\end{cases}
\end{align}
where $\bmsigma_{\pm}=|+\rangle\langle -|$ and $|\pm\rangle$ are the $\bmsigma_{\! \rm x}$ eigenstates with $\pm 1$ eigenvalues. The protocols then effectively implement the target gate~(\ref{eq:TargetGate}) at a distance at the cost of additional Gaussian noise operators ${\cal N}_{x(p)}^{(\case)}$, explicitly reported in \cite{SuppMat}, that collect both the mediator and channel noise modes. Notably, while ${\cal N}_x^{(\case)}$ is an additive term that brings thermal noise to quadrature $x_B$ , ${\cal N}_p^{(\case)}$ acts very nonlinearly, exponentially suppressing coherence in the qubit subsystem. As a result, if $A$ and $B$ are initialized in the qubit ground state $|g\rangle=(|+\rangle+|-\rangle)/\sqrt{2}$ and oscillator vacuum $|0\rangle$, the bipartite output state reads \cite{SuppMat}:
\begin{align}\label{eq:NonLocalBipartiteState}
\Xi_{AB}^{(\case)}=& \frac12 \Bigg\{ |+\rangle_A\langle +| \otimes D_B(\alpha) \rho_\case  D_B^\dagger(\alpha)  \nonumber \\
& +|-\rangle_A\langle -|  \otimes D_B(-\alpha) \rho_\case  D_B^\dagger(-\alpha)  \nonumber \\
&+ e^{-2 \Gamma_\case \alpha^2} |+\rangle_A\langle -| \otimes D_B(\alpha) \rho_\case  D_B^\dagger(-\alpha) + {\rm h.c.} \Bigg\} \, , 
\end{align}
where $\Gamma_\case= {\rm Var}[{\cal N}_p^{(\case)}]$ and $\rho_\case$ is a Gaussian (squeezed-thermal) state with null first moments and covariance matrix:
\begin{align}\label{eq:Sigmarhos}
\boldsymbol\Sigma_B=
\begin{pmatrix}
1+ V_x & 0 \\
0 & 1
\end{pmatrix} \, ,
\quad V_x={\rm Var}[{\cal N}_x^{(\case)}]\, .
\end{align}
For lossless channel ($T=1$) the gate generates the entangled DV-CV cat state $|\Psi\rangle_{AB}= (|+\rangle|\alpha\rangle+|-\rangle|-\alpha\rangle)/\sqrt{2}$ \cite{Rempe2019}, whilst if $T<1$ we obtain a partially coherent superposition of the displaced mixed bulk state $\rho_\case$. That is, channel losses have the twofold effect of adding phase-sensitive Gaussian noise to $\rho_\case$ and damping quantum interference in the $\{|\pm\rangle\}$ basis with rate $2\Gamma_\case\alpha^2$. Their impact might be partially mitigated by using pre- and post- optical amplification \cite{Circuit4, Notarnicola2026, Jeannic2018}.

In light of this, we characterize the built gates in terms of remote state preparation. Here we consider conditional remote preparation of CV cat-like states by qubit measurement in the $\bmsigma_{\! \rm z}$ basis $\{|g\rangle,|e\rangle\}$, whereas the opposite case of qubit superpositions induced by CV measurements is discussed in \cite{SuppMat}.
In particular, if the atom is found in $|e\rangle=(|+\rangle - |-\rangle)/\sqrt{2}$, $\Xi_{AB}^{(\case)}$ is projected to the odd cat-like superposition state:
\begin{align}\label{eq:OddCat}
\rho_B^{(\case)}&= \frac{1}{4 P_{e}^{(\case)}} \Bigg\{ D_B(\alpha) \rho_\case  D_B^\dagger(\alpha)  + D_B(-\alpha) \rho_\case  D_B^\dagger(-\alpha) \nonumber \\
&\hspace{1.5cm}- e^{-2 \Gamma_\case \alpha^2}\left(D_B(\alpha) \rho_\case  D_B^\dagger(-\alpha) + {\rm h.c.} \right)\Bigg\} \, ,
\end{align}
$P_{e}^{(\case)}=(1-e^{-2 \left(1+\Gamma_\case\right) \alpha^2})/2$ being the qubit detection probability, that for lossless channel reduces to the odd cat state $|\cat^{(-)}\rangle \propto |\alpha\rangle-|-\alpha\rangle$. Therefore, we evaluate the quality of the nonlocal gates~(\ref{eq:NonLocalGate}) via Wigner negativity of~(\ref{eq:OddCat}), and optimize the input mediator squeezing $s=\langle x_M^2\rangle$ and the local QND gain $G$ in Fig.~\ref{fig:01-Protocols}(a-d) to minimize the Wigner function $W^{(\case)}(x,y)$ of $\rho_B^{(\case)}$ in the origin, where the target state $|\cat^{(-)}\rangle $ gets absolute minimum, namely $W^{(\case)}_{\rm min}= \min_{s, G} W^{(\case)}(0,0)$. With those optimized parameters we further compute fidelity with the target state $F^{(\case)}=\langle \cat^{(-)}|\rho_B^{(\case)}|\cat^{(-)}\rangle$ and purity $\mu^{(\case)}=\Tr[(\rho_B^{(\case)})^2]$ as global state quantifiers.
The optimal configuration for the $\SB$ scheme is achieved for a finite squeezing level $s_\SB=(1-T)/T$, for which $V_x^{(\SB)}=2G^2_\SB(1-T)$ and $\Gamma_\SB=2(1-T)/G^2_\SB$, whereas, given independence from $p_M$, the $\GP$ protocol reaches its maximum performance in the limit $s_\GP\to0$ of arbitrary large $x_M$ squeezing, with $V_x^{(\GP)}=G^2_\GP(1-T)/(1+T)<V_x^{(\SB)}$ and $\Gamma_\SB=(1-T^2)/G^2_\GP T<\Gamma_\SB$. Instead, the optimized QND gains $G_{\case}$ are found numerically, as increasing functions of the channel losses \cite{SuppMat}.

\begin{figure*}
\includegraphics[width=1.\linewidth]{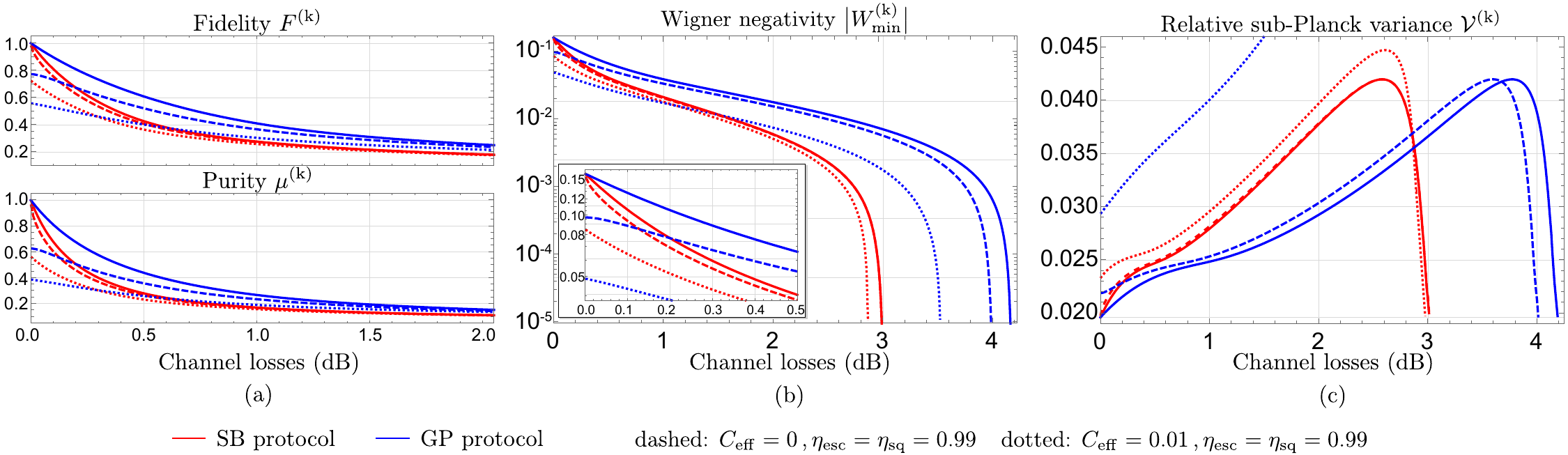}
\caption{(a) Fidelity $F^{(\case)}$ and purity $\mu^{(\case)}$, (b) log plot of Wigner negativity $|W^{(\case)}_{\rm min}|$, zoomed in the inset for small loss, and (c) relative sub-Planck variance ${\cal V}^{(\case)}$ of state $\rho_B^{(\case)}$, for the $\case=\SB,\GP$ protocols, as a function of the single channel losses, equal to $-10\log_{10}(T)$ dB. While fidelity and purity rapidly decay with the losses, both $|W^{(\case)}_{\rm min}|$ and ${\cal V}^{(\case)}$ are sub-critically affected by the channel. ${\cal V}^{(\case)}$ is a non-monotonic function, being it independent of $V_x^{(\case)}$. In all figures, we set $\alpha=5$. Solid lines refer to ideal realization of the $\CD$ gate ($\Ceff=0, \etaesc=1$), while dashed and dotted ones correspond to cases $\Ceff=0, \etaesc<1$ and $\Ceff>0, \etaesc<1$, respectively. For ideal $\CD$ gates, $\GP$ outperforms $\SB$ for all $T\le 1$: for $1-T\ll 1$ we have a factor-2 slower decay rate in all the previous quantities, while for large losses Wigner negativity is preserved up to $T_{\rm min}^{(\SB)}=1/2 \approx 3$ dB and $T_{\rm min}^{(\GP)}=(3-\sqrt{5})/2 \approx 4.2$ dB. For realistic $\CD$ gates with $\etaesc<1$, $\SB$ becomes more robust than $\GP$ for $1-T\ll1$, while for increasing losses we observe a crossing and the $\GP$ advantage is restored. The $\EB$ and $\BM$ protocols, being advantageous for prior or posterior entanglement generation, are equivalent to $\SB$ in the large anti-squeezing limit $\langle p_{M_{1(2)}}^2\rangle \to 0$ \cite{SuppMat}.
}\label{fig:02-WNeg}
\end{figure*}

\begin{figure*}
\includegraphics[width=0.99\linewidth]{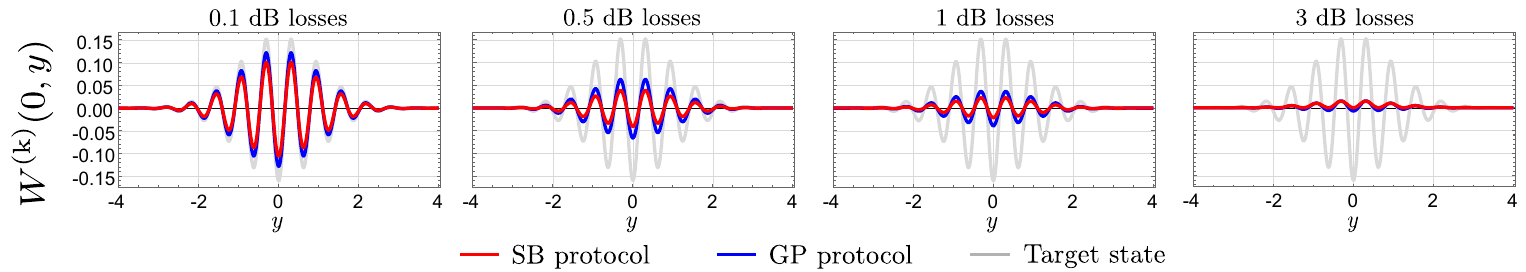}
\caption{Cuts of the Wigner function $W^{(\case)}(0,y)$ of state $\rho_B^{(\case)}$, $\case=\SB,\GP$, along the $y$ axis of phase space. The channel losses damp the Wigner negative oscillations, that eventually vanish for $T\approx T_{\rm min}^{(\case)}$. Still, in this limit sub-Planck structures are preserved, being now confined in the Wigner-positive region. Here, we consider ideal $\CD$ gate realization ($\Ceff=0, \etaesc=1$) and $\alpha=5$.
}\label{fig:03-PhaseSpace}
\end{figure*}

{\it Results.---} Fidelity and purity of $\rho_B^{(\case)}$ for the $\case=\SB,\GP$ protocols, reported in Fig.~\ref{fig:02-WNeg}(a), are pronouncedly decreasing functions of the channel losses, mainly due to the phase-sensitive Gaussian noise~(\ref{eq:Sigmarhos}) along quadrature $x_B$, that enlarge the Gaussian peaks centered at $\pm 2 \alpha$ in the phase space, see \cite{SuppMat}. In the relevant small-loss limit we then find:
\begin{align}\label{eq:FidelityExp}
F^{(\case)} &\approx 1- \lambda_\case \alpha (1-T) \,, \nonumber \\
\mu^{(\case)} &\approx 1- 2 \lambda_\case \alpha (1-T) \, \quad \mbox{for } 1-T\ll1\,, \,\alpha\gg 1\,,
\end{align}
with $\lambda_\SB= 2$ and $\lambda_\GP=1$, so that $\GP$ get a factor 2-slower decay rate than $\SB$.
Concurrently, Wigner negativity and cut of the Wigner function $W^{(\case)}(0,y)$ along the $y$ phase-space direction, displayed in Fig.s~\ref{fig:02-WNeg}(b) and~\ref{fig:03-PhaseSpace}, respectively, are sub-critically reduced by the channel losses: $W^{(\case)}_{\rm min}$ shows a nearly linear scaling for few dB losses [see also inset of Fig.~\ref{fig:02-WNeg}(b)], while the negative minima in $W^{(\case)}(0,y)$ are similarly suppressed by the damping factor $\Gamma_\case$, see~(\ref{eq:OddCat}). The $\GP$ scheme proves more robust than $\SB$, as $|W^{(\GP)}_{\rm min}| \ge |W^{(\SB)}_{\rm min}|$ for all $T\le 1$, and for $1-T \ll 1$ and $\alpha\gg 1$ we have:
\begin{align}
W^{(\case)}_{\rm min} \approx\W0 + \lambda_\case \, \frac{\alpha (1-T)}{\pi}\, , \qquad \case=\SB,\GP \, ,
\end{align}
$\W0=-1/2\pi$ being the Wigner minimum for the target state $|\cat^{(-)}\rangle$, confirming the $\GP$ factor-2 advantage over $\SB$.

Wigner negativity then vanishes at finite transmissivity $T_{\rm min}>0$: we have $T_{\rm min}^{(\SB)}=1/2 \approx$ 3 dB, consistently with the well known 50\% loss rule demonstrated in \cite{Buzek, Zurek1, Zurek2, Filip20133dB}, whereas $\GP$ breaks the 50\% limit and achieves $T_{\rm min}^{(\GP)}=(3-\sqrt{5})/2 \approx 4.2$ dB. This is due to combination of the $\GP$ effect, that reduces the excess noises $V_x^{(\GP)}, \Gamma_\GP$ despite the double channel use, making them independent of $p_M$, and the final conditional displacement in Fig.~\ref{fig:01-Protocols}(d). The Wigner negativity generated in $M$ by $\CD(\alpha')$ and transferred to $B$ by QND is indeed erased after 3 dB losses, but the subsequent gate $\CD(\alpha'')$ locally creates a further amount of QNG superposition, that is now entirely transfered to $B$ without dissipation by the CC channel (assumed lossless) and displacement $D(\gamma)$, achieving perfect remote creation of Wigner negativity \cite{RemoteNeg1,RemoteNeg2,RemoteNeg3,RemoteNeg4}. The CC-assisted stage of the $\GP$ scheme thus effectively acts as an ideal quantum channel $A\to B$, that partially mitigates the detriments of the two lossy channels and extends the negativity survival beyond the 3 dB limit \cite{Filip2001, Serafini2004, Filip2013, Park2022, Circuit4, Crescimanna2025}.

Moreover, in the limit $T\to T_{\rm min}^{(\case)}$ the optimal gain $G_\case$ diverges \cite{SuppMat}, and $V_x^{(\case)} \to \infty, \Gamma_\case\to 0$: in turn, the interference terms in~(\ref{eq:OddCat}) and oscillations of $W^{(\case)}(0,y)$ are maintained even after $W^{(\case)}_{\rm min}$ vanishes, albeit confined in the Wigner-positive region.
To this aim, in Fig.~\ref{fig:02-WNeg}(c) we also evaluate the relative sub-Planck variance ${\cal V}^{(\case)}={\cal V}^{(\case)}_\sP/\langle p_B^2\rangle$, namely the ratio between the variances of the sub-Planck structure ${\cal V}^{(\case)}_\sP$ in $W^{(\case)}(0,y)$ \cite{Moore2026} and its corresponding Gaussian envelope. ${\cal V}^{(\case)}$ is a non-monotonic function of the channel losses, being it independent of $V_x^{(\case)}$, see \cite{SuppMat}. For small losses $1-T\ll 1$ it increases linearly as ${\cal V}^{(\case)} \approx \V0 + \lambda_\case (1-T)/4\alpha$ for $\alpha\gg 1$, whilst, for $T\approx T_{\rm min}^{(\case)}$, $\Gamma_{\rm k} \to 0$ and we observe revival of the momentum-like-sensitive features, that makes ${\cal V}^{(\case)}$ re-approach the target-state value. Analogous behavior is observed for the momentum-displacement sensitivity \cite{SuppMat}.

{\it Robustness to imperfect CD gate realization.---} The hybrid $\CD$ interaction required for the proposed protocols is implemented by the cavity QED setup in \cite{Aoki2026}, where a traveling optical mode is reflected to a cavity containing a driven double-$\Lambda$ atom, largely detuned to suppress excited states occupancy and realize a qubit, see \cite{SuppMat} . The steady-state dynamics induces qubit-mode gate for detuning $\Delta\gg \gamma$ \footnote{In the presence of finite-length optical pulses, population of the atom excited states is suppressed for sufficiently large pulse duration $\tau$, namely ${\rm g}^2 \tau (1+1/\kappa \tau)^{-2} \gg \kappa \alpha^2$, $\kappa=\kappa_c+\kappa_l$ or, equivalently:
$$ \kappa \tau \gg 1 \qquad  \mbox{and} \qquad \tau \gg \frac{\alpha^2}{\gamma \, C} \, ,$$
$C$ being the standard cooperativity \cite{Aoki2026, Aoki2025}. For arbitrary long pulses these conditions are automatically satisfied in the stationary regime $\tau\to\infty$, while for finite-time dynamics they impose a tradeoff between target displacement amplitude $\alpha$, pulse length, cooperativity and detuning, which should satisfy $\Delta \gg \gamma$.}, characterized by escape efficiency and effective cooperativity \cite{SuppMat}:
\begin{align}
\etaesc=\frac{\kappa_c}{\kappa_c+\kappa_l}\le 1 \quad \mbox{and} \quad \Ceff= C \, \left(\frac{\gamma}{\Delta}\right)^2 \, ,
\end{align}
where $\kappa_{c(l)}$ and $\gamma$ are the cavity-signal (losses) coupling and spontaneous emission rates, and $C={\rm g}^2/\gamma(\kappa_c+\kappa_l)$ is the usual cooperativity \cite{Ulrik2022, NotarnicolaCat}. The ideal $\CD$ gate is retrieved with $\etaesc=1$ and negligible spontaneous emission ($\Ceff= 0$).

In the presence of cavity imperfections, the resulting nonlocal gates maintain the structure~(\ref{eq:NonLocalGate}), where ${\cal N}_{x(p)}^{(\case)}$ now include also the cavity-losses and spontaneous emission modes \cite{SuppMat}, resulting in larger noise variances $V_x^{(\case)}$ and $\Gamma_\case$.
The corresponding gate quantifiers are depicted in Fig.~\ref{fig:02-WNeg}, where we also include losses in the squeezing preparation of the mediator, such that $\langle x_M^2\rangle= \etasq s + 1-\etasq$, $\etasq\le 1$ \cite{OPONotarnicola, OPA2021, Notarnicola2026,Junker2026}.
The $\SB$ and $\GP$ schemes now behave differently. In the case $\Ceff=0, \etaesc<1$ (dashed lines), $\GP$ is more severely degraded by $\etaesc$, and for $1-T\ll 1$ and $\alpha\gg1$ we find \cite{SuppMat}:
\begin{subequations}
\begin{align}
W^{(\SB)}_{\rm min} &\approx \W0 + \frac{\alpha}{\pi} \sqrt{(1-T) \left(1-\etasq(4 \etaesc-3)\right)} \, , 
\end{align}
\begin{align}
W^{(\GP)}_{\rm min} &\approx \W0 + \frac{4 \alpha (1-\etaesc)}{\pi} + \nonumber \\
& \hspace{2.cm}  \frac{(1-T) \alpha \left(1-12 \alpha  (1-\etaesc)\right)}{\pi} \, ,
\end{align}
\end{subequations}
interestingly swapping the $\GP$ enhancement over $\SB$ in the small loss limit, see inset of Fig.~\ref{fig:02-WNeg}(b). Still, the $\GP$ curves decay slower, so that for larger losses we observe a crossing, and the $\GP$ advantage is eventually restored. However, $\SB$ preserves the 3~dB limit of Wigner negativity, while the $\GP$ maximum tolerable loss is reduced with $\etaesc$. 
Further degradation for both protocols is observed in the fully noisy case $\Ceff>0, \etaesc<1$ (dotted lines), where nonzero $\Ceff$ reduces both the maximum tolerable loss and $W^{(\case)}_{\rm min}$ value at $T=1$. 

{\it Conclusions.---} In this Letter, we proposed protocols for a $\CD$ gate at a distance, using the cavity-QED based interaction in \cite{Aoki2026} and QND coupling, and mediators with different quantum features, i.e. squeezing and geometric phase effect. We characterized the resulting nonlocal gates via remote Wigner negativity creation, addressing essential robustness to small losses and high-quality realizations of the cavity QED system: we proved the $\SB$ scheme more robust for small losses, whilst $\GP$ useful for larger ones in the first proof-of-principle tests, being it able to preserve negativity beyond 3 dB losses. 

Our results offer an essential tool towards distributed DV-CV quantum computing, since: (i) nonlocal $\CD$ gates are crucial to extend hybrid loss mitigation strategies \cite{Park2022} and entanglement distillation \cite{Ralph1, Zhang2022} at a distance; (ii) sequential application of our schemes enables gate operations that can be proved by both deterministic cat-state preparation, with fidelity scaling as $F^{(\case)} - \pi^2/64\alpha^2$ \cite{Girvin2026, SIngh2026}, and synthesis of entangled cats $|\Phi\rangle \propto |\alpha\rangle|\alpha\rangle \pm |-\alpha\rangle|-\alpha\rangle$ \footnote{If ideal $\CD(\alpha)$ gate is applied to two subsequent vacuum pulses, we obtain the hybrid entangled multi-mode state $|\Psi\rangle \propto |+\rangle|\alpha\rangle|\alpha\rangle + |-\rangle|-\alpha\rangle|-\alpha\rangle$. Eventual measurement in the $\bmsigma_{\! \rm z}$ basis then conditionally yields the entangled cat states $|\Phi\rangle \propto|\alpha\rangle|\alpha\rangle \pm |-\alpha\rangle|-\alpha\rangle$. This procedure can be made deterministic by extending the strategies in \cite{NotarnicolaCat, Girvin2026, SIngh2026}.}. They also find broader application to hybrid quantum information processing, e.g. hybrid teleportation \cite{Takeda2013Tel} and quantum repeaters \cite{Repeater2006}, sensing \cite{Gilmore2017, Flumann2018, Park2023Sens}, and gated qubit readout \cite{Readout}.

The proposed protocols can be further translated to different hybrid DV-CV platforms, including circuit QED with traveling microwaves \cite{Blaise2021, Reuer2022, Casariego2023, Flying2024} and waveguide QED \cite{Waveguide1,Lodhal1,Lodhal2,Lodhal3}, enabling entanglement between atomic qubits and different CV systems, e.g. atomic ensembles \cite{Liu2016} or optomechanical setups \cite{Fathi2022, Park2024QST}. Possible extensions include generalization to {\it qudit}-conditioned displacement gates \cite{EvenHaim2025}, implementable in both circuit QED \cite{DiringerCNOT} and quantum rotor systems \cite{Rotor1,Rotor2,Rotor3,Rotor4, Rotor5}, as well as deterministic realization of nonlocal DV-DV gates \cite{Juanes2026, Kulikov2026} through CV optical mediators.

{\it Acknowledgements.---} M.N.N. acknowledges the QuantERA project CLUSSTAR (8C2024003) of the MEYS of the Czech Republic. Project CLUSSTAR has received funding from the EU Horizon Programme under Grant Agreement No. 731473 and 101017733 (QuantERA). R.F. acknowledges the EU Horizon Programme under Grant Agreement No.101080173 (CLUSTEC), No. 101257526 (SUPERSPIN) and the project CZ$.02.01.010022\_0080004649$ (QUEENTEC) of the EU and the Czech Ministry of Education, Youth and Sport. \nocite{Olivares2021, Paris2012, Ferraro2005, Olivares2012, Serafini2017, cPBS, Breuer2002, Collett1984, Wiseman2009, Morea2023, Metaplectic1, Metaplectic2, DistSq, Hage2007,Marek2007, Fiurasek2025, DispSensing_2002,DispSensing_2004, NotarnicolaKerr, NotarnicolaAmp, EntanglementDist1, EntanglementDist2, Coherence1, Coherence2}

{\it Data availability.---} The data generation codes supporting the findings of this manuscript are openly available on Zenodo \cite{Zenodo}.


\bibliography{BiblioHybrid.bib}


\end{document}


\title{Nonlocal hybrid Rabi gate via cavity quantum electrodynamics. Supplemental material}
\author{Michele N.~Notarnicola}
\affiliation{Department of Optics, Palack\'y University,
17. Listopadu 12, 779 00 Olomouc (Czech Republic) }

\author{Radim Filip}
\affiliation{Department of Optics, Palack\'y University,
17. Listopadu 12, 779 00 Olomouc (Czech Republic) }
\date{\today}
\begin{abstract}

\end{abstract}
\maketitle

\section{Detailed derivation of the nonlocal CD gates}\label{sec:NonlocalCD}

\begin{figure}
\includegraphics[width=0.55\linewidth]{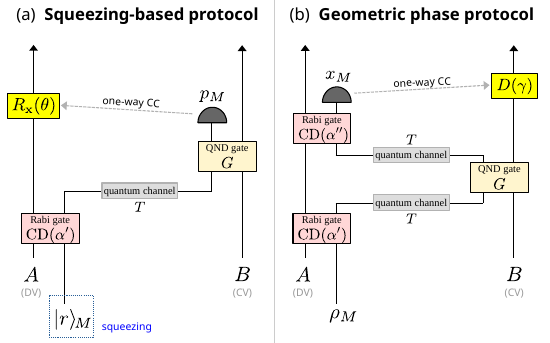}
\caption{Schematic representations of the (a) squeezing-based ($\SB$) and (b) geometric phase ($\GP$) protocols.}\label{fig:S01-Protocols}
\end{figure}

\subsection{Operators transformation in the Heisenberg picture}

In this Section, we extensively derive the operator transformations associated with the discussed nonlocal conditional displacement ($\CD$) protocols  in the Heisenberg picture. We start noting that the $\CD$ gate, equal to $\CD(\alpha)= \exp(-i \alpha \bmsigma_{\! \rm x} p)$  for $\alpha\ge 0$, acts as a qubit-controlled displacement of the position-like quadrature $x$, while the momentum-like $p$ is left unchanged. Conversely, $\CD(\alpha)$ acts on the qubit as a quadrature $p$-controlled rotation about the $\rm x$ axis of the Bloch sphere, that commutes with $\bmsigma_{\! \rm x}$, but affects the off-diagonal terms $\bmsigma_{\pm}=|+\rangle\langle -|$ as $\bmsigma_{\pm}'=\CD^\dagger (\alpha) \bmsigma_{\pm} \CD(\alpha)= e^{i \alpha p} |+\rangle\langle -| e^{i \alpha p}= e^{2i \alpha p} \bmsigma_{\pm}$, where $|\pm\rangle$ are the $\bmsigma_{\! \rm x}$ eigenstates. Therefore, the gate is characterized by the Heisenberg transformation:
\begin{align}\label{eq:CDGate}
\begin{cases}
\bmsigma_{\! \rm x}'=\bmsigma_{\! \rm x} \,, \qquad \bmsigma_{\pm}'= \bmsigma_{\pm} \, e^{2i \alpha \, p} \, , \\
x'=x+2\bmsigma_{\! \rm x} \alpha \,, \qquad p'=p \, ,
\end{cases}
\end{align} 
where the quadrature operators are expressed in shot noise units, $[x,p]=2i$ \cite{NotarnicolaTesi}. That is, the gate establish a hybrid nondemolition interaction, where information encoded in the nondemolishing DV operator $\bmsigma_{\! \rm x}$ is transmitted to the $x$ quadrature, at the expense of a $p$-dependent phase term in the off-diagonal variable $\bmsigma_{\pm}$. 
On the other hand, the CV quantum nondemolition (QND) gate $U_{AB}(G)=e^{-i G \, x_A p_B/2}$ of gain $G\in \mathbb{R}$ is associated with the modes evolution:
\begin{align}
\begin{cases}
x_A'=x_A \,, \qquad p_A'=p_A- G \, p_B \, , \\
x_B'=x_B+ G \, x_A \,, \qquad p_B'=p_B \, ,
\end{cases}
\end{align} 
with nondemolishing variables $x_A$ and $p_B$ \cite{Filip2004, Notarnicola2026}.

Given these preliminary considerations, we first address the squeezing-based ($\SB$) protocol, schematized in Fig.~\ref{fig:S01-Protocols}(a). It begins with gate $\CD(\alpha')$ between Alice ($A$) and a pure-squeezed mediator ($M$), with $\alpha'=\alpha/G \sqrt{T}\ge0$, that lets the DV and CV operators evolve as:
\begin{align}
&\bmsigma_{\! \rm x}^{\rm (i)}=\bmsigma_{\! \rm x} \,, \qquad \bmsigma_{\pm}^{\rm (i)}= \bmsigma_{\pm} e^{ \frac{ 2i p_M \alpha}{G \sqrt{T}}} \, , \nonumber \\[1ex]
&x_M^{\rm (i)}=x_M+ \frac{2\bmsigma_{\! \rm x} \alpha}{G \sqrt{T}} \,, \qquad p_M^{\rm (i)}=p_M \, .
\end{align} 
Thereafter, the mediator is sent through the channel of transmissivity $T\le1$, obtaining:
\begin{align}
x_M^{\rm (ii)}= \sqrt{T} x_M^{\rm (i)} + \sqrt{1-T} x_\ch \,, \qquad p_M^{\rm (ii)}= \sqrt{T} p_M + \sqrt{1-T} p_\ch \, ,
\end{align} 
$x_\ch,p_\ch$ being the channel noise quadrature operators, considered in the vacuum for optical frequencies, i.e. $\langle x_\ch^2\rangle=\langle p_\ch^2\rangle=1$.
Bob ($B$) then collects $M$ and implements QND coupling of gain $G\ge0$:
\begin{align}
&x_M^{\rm (iii)}= x_M^{\rm (ii)} \,, \qquad p_M^{\rm (iii)}= p_M^{\rm (ii)} - G \, p_B \, ,\nonumber  \\
&x_B^{\rm (iii)}= x_B + G \, x_M^{\rm (ii)} \,, \qquad p_B^{\rm (iii)}= p_B \, ,
\end{align} 
after which he measures quadrature $p_M^{\rm (iii)}$ and classically communicate the result $\bar{p}$ to Alice, who implements the conditional rotation $R_{ \rm x}(\theta)=e^{-i \theta \bmsigma_{\! \rm x}/2}$, $\theta=-2\alpha \bar{p}/G$ so that:
\begin{align}
\bmsigma_{\! \rm x}^{\rm (iv)}=\bmsigma_{\! \rm x} \,, \qquad \bmsigma_{\pm}^{\rm (iv)}= \bmsigma_{\pm}^{\rm (i)} e^{-2i p_M^{\rm (iii)} \, \alpha/G} \, .
\end{align} 
Eventually, the overall transformation for $A$ and $B$ is found as:
\begin{align}\label{eq:NonLocalGate}
\begin{cases}
\bmsigma_{\! \rm x}'=\bmsigma_{\! \rm x} \,, \qquad \bmsigma_{\pm}'= \bmsigma_{\pm} e^{2i \alpha \left( p_B + {\cal N}_p^{(\SB)} \right) } \, , \\
x_B'=x_B+2\bmsigma_{\! \rm x} \alpha + {\cal N}_x^{(\SB)} \,, \qquad p_B'=p_B \, ,
\end{cases}
\end{align}
that realizes the target gate~(\ref{eq:CDGate}) at a distance up to the Gaussian noise operators:
\begin{align}\label{eq:NoiseSB}
{\cal N}_x^{(\SB)}= G  \left( \sqrt{T} x_M + \sqrt{1-T} x_\ch \right) \quad \mbox{and} \quad
{\cal N}_p^{(\SB)}= \frac{\sqrt{1-T}}{G} \left( \sqrt{\frac{1-T}{T}} p_M -p_\ch \right) \, ,
\end{align}
that collect mediator squeezing and channel noise.

With analogous method, we approach the geometric phase ($\GP$) protocol of Fig.~\ref{fig:S01-Protocols}(b). Now, we have gate $\CD(\alpha')$, $\alpha'=\sqrt{T}\alpha/G\ge0$ between $A$ and a (possibly mixed) squeezed mediator $M$:
\begin{align}
&\bmsigma_{\! \rm x}^{\rm (i)}=\bmsigma_{\! \rm x} \,, \qquad \bmsigma_{\pm}^{\rm (i)}= \bmsigma_{\pm} e^{\frac{2i p_M \alpha \sqrt{T}}{G}} \, , \nonumber \\[1ex]
&x_M^{\rm (i)}=x_M+ \frac{2\bmsigma_{\! \rm x}\alpha \sqrt{T}}{G} \,, \qquad p_M^{\rm (i)}=p_M \, .
\end{align} 
The mediator then undergoes the first passage through the channel and is coupled to $B$ by QND of gain $G\ge0$:
\begin{align}
&x_M^{\rm (ii)}= \sqrt{T} x_M^{\rm (i)} + \sqrt{1-T} x_{\ch,1} \,, \qquad p_M^{\rm (ii)}= \sqrt{T} p_M + \sqrt{1-T} p_{\ch,1} - G \, p_B \, ,\nonumber  \\
&x_B^{\rm (ii)}= x_B + G \left(\sqrt{T} x_M^{\rm (i)} + \sqrt{1-T} x_{\ch,1}\right) \,, \qquad p_B^{\rm (ii)}= p_B \, .
\end{align} 
Subsequently, $M$ is sent for the second time through the channel towards Alice:
\begin{align}
x_M^{\rm (iii)}= \sqrt{T} x_M^{\rm (ii)} + \sqrt{1-T} x_{\ch,2} \,, \qquad p_M^{\rm (iii)}= \sqrt{T} p_M^{\rm (ii)} + \sqrt{1-T} p_{\ch ,2}\, ,
\end{align} 
and another hybrid gate $\CD(\alpha'')$, $\alpha''=-\alpha/G\sqrt{T} \le 0$ is implemented, such that:
\begin{align}
&\bmsigma_{\! \rm x}^{\rm (iv)}=\bmsigma_{\! \rm x} \,, \qquad \bmsigma_{\pm}^{\rm (iv)}= \bmsigma_{\pm}^{\rm (i)} e^{- \frac{2i p_M^{\rm (iii)}\alpha}{G  \sqrt{T}}} \, , \nonumber \\[1ex]
&x_M^{\rm (iv)}=x_M^{\rm (iii)}- \frac{2\bmsigma_{\! \rm x}\alpha}{G \sqrt{T}} \,, \qquad p_M^{\rm (iv)}=p_M^{\rm (iii)} \, .
\end{align}
Finally, quadrature $x_M^{\rm (iv)}$ is measured and outcome $\bar{x}$ communicated to $B$, who performs the conditional displacement $D(\gamma)$, $\gamma=-G \sqrt{T} \bar{x}/2(1+T)\le 0$, namely:
\begin{align}
x_B^{\rm (v)}= x_B^{\rm (ii)} - \frac{G \sqrt{T} x_M^{\rm (iv)}}{1+T} \,, \qquad p_B^{\rm (v)}= p_B \, .
\end{align} 
Eventually, the $\GP$ transformation for $A,B$ takes the same structure~(\ref{eq:NonLocalGate}) as the $\SB$, where the noise modes now read:
\begin{align}\label{eq:NoiseGP}
{\cal N}_x^{(\GP)}= \frac{G}{1+T}  \left[ \sqrt{T} x_M + \sqrt{1-T} \left(x_{\ch,1}-\sqrt{T} x_{\ch,2} \right) \right]  \quad \mbox{and} \quad
{\cal N}_p^{(\GP)}= \frac{\sqrt{1-T}}{G} \left( p_{\ch,1} + \frac{p_{\ch,2}}{\sqrt{T}} \right)  \, ,
\end{align}
that, unlike the $\SB$ case, are independent of the mediator anti-squeezed quadrature $p_M$ thanks to the geometric phase effect.

\subsection{A tricky calculation}
Before presenting calculations for the Schr\"odinger picture, we address an auxiliary problem, whose result will be useful for the following calculations. We consider two bosonic modes $a$, $b$, $[a,a^\dagger]=[b,b^\dagger]=1$ and $[a,b]=0$, coupled by beam splitter interaction $U_{\rm BS}=\exp[\arccos{(\sqrt{T})} (a^\dagger b- a b^\dagger)]$ of transmissivity $T\le 1$ \cite{Olivares2021}. Modes $a$ and $b$ are prepared in an arbitrary state $\rho_a$ and the vacuum $|0\rangle_b$, respectively, and we wish to compute the following object:
\begin{align}\label{eq:Aoperator}
\mathbb{A}= \Tr_b \left[ U_{\rm BS} \left( D(\alpha) \rho_a D^\dagger (\beta) \otimes |0\rangle_b\langle 0| \right)  U^\dagger_{\rm BS} \right] \, ,
\end{align}
where $D(\alpha(\beta))$ are displacement operators, $\alpha,\beta\ge0$, and $\Tr_b$ denotes partial trace over mode $b$ \cite{Paris2012}. We first apply the beam splitter operator to both displacements and obtain $\mathbb{A} = D(\sqrt{T}\alpha) \, \mathbb{B} \, D^\dagger(\sqrt{T}\beta)$, with $\mathbb{B}=  \Tr_b[ {\cal R}_{ab}']$ and
\begin{align}
{\cal R}_{ab}'=D_b(-\sqrt{1-T}\alpha) \,{\cal R}_{ab} \, D_b^\dagger(-\sqrt{1-T}\beta) \, \quad \mbox{and} \quad {\cal R}_{ab}=U_{\rm BS} \left(\rho_a \otimes |0\rangle_b\langle 0|  \right)  U^\dagger_{\rm BS}\, ,
\end{align}
where the pedix denotes the mode over which the displacement is performed.
The former representation is particularly fit for the Wigner-function formalism. Indeed, the Wigner function of an arbitrary quantum state $\rho'=D(\gamma) \rho D^\dagger (\delta)$ reads \cite{Ferraro2005, Olivares2012}:
\begin{align}\label{eq:Wcalc}
W[\rho'](\zeta) &= \frac{2}{\pi} \Tr\left[D(-\zeta) \rho' D(\zeta) \,  \Pi\right] = \frac{2}{\pi} \Tr\left[ \rho' D(2\zeta) \, \Pi \right] \nonumber \\
&= \frac{2}{\pi} \Tr \Big[ D(\gamma) \rho \underbrace{D (-\delta) D(2\zeta)}_{D(2\zeta-\delta) e^{- 2i\Im(\delta \zeta^*)}} \, \Pi \Big]  = \frac{2 e^{- 2i \, \Im(\delta \zeta^*)}}{\pi} \Tr \Big[ \rho \underbrace{D(2\zeta-\delta) D(-\gamma)}_{D(2\zeta-\delta-\gamma) e^{-i \, \Im[(2\zeta-\delta) \gamma^*]} } \, \Pi \Big]  \nonumber \\
&= e^{-i \, \Im \left( 2 \delta \zeta^*+(2\zeta-\delta) \gamma^* \right)} \, W[\rho] \left(\zeta - \frac{\gamma+\delta}{2} \right) \, ,
\end{align}
where we used the displacement composition rule \cite{Serafini2017}, and $\Pi=(-1)^{a^\dagger a}$ being the parity operator. If $\gamma,\delta \in \mathbb{R}$ the expression further simplifies to:
\begin{align}\label{eq:Wcalc}
W[\rho'](x,p) = e^{-i \, p (\gamma-\delta)} \,\, W[\rho] \left(x-(\gamma+\delta), p \right) \, ,
\end{align}
where we passed to Cartesian coordinates by setting $\zeta=(x+ip)/2$, consistently with shot noise units \cite{NotarnicolaTesi,Ferraro2005,Olivares2012}. That is, we induce a displacement in the Wigner function of state $\rho$ along the $x$ direction of the phase space, together with an additional $p$-dependent phase term. 
Accordingly, Eq.~(\ref{eq:Wcalc}) implies that:
\begin{align}
W\left[{\cal R}_{ab}'\right](x_a,p_a,x_b,p_b) = e^{i \sqrt{1-T} p_b (\alpha-\beta)} \,\, W\left[{\cal R}_{ab}\right] \left(x_a,p_a, x_b+\sqrt{1-T} (\alpha+\beta), p_b \right) 
\end{align}
and
\begin{align}\label{eq:WbbB}
W \left[\mathbb{B} \right] (x_a,p_a) &= \int_{\mathbb{R}^2} dx_b dp_b \, W\left[{\cal R}_{ab}'\right](x_a,p_a,x_b,p_b) \nonumber \\[1ex]
&=e^{-\frac{\kappa}{2}  (1-T)(\alpha-\beta)^2} \,\, e^{- i \Delta \sqrt{T} (\alpha-\beta) p_a} \,\, W\left[{\cal R}_{a}\right] \left(x_a,p_a \right) \, ,
\end{align}
with
\begin{align}\label{eq:KD}
\kappa= \frac{{\cal V}_p}{T {\cal V}_p + 1-T} \quad \mbox{and} \quad \Delta= \frac{(1-T)({\cal V}_p-1)}{T {\cal V}_p + 1-T} \, ,
\end{align}
${\cal V}_{x(p)}={\rm Var}[x_a(p_a)]$, and ${\cal R}_{a}= \Tr_b[ {\cal R}_{ab}]$ being a Gaussian state with null first moments and covariance matrix:
\begin{align}
{\boldsymbol\Sigma}_a =
\begin{pmatrix}
T {\cal V}_x+1-T && 0 \\
0 && T {\cal V}_p+1-T
\end{pmatrix} \, .
\end{align}

Finally, by comparing Eq.s~(\ref{eq:Wcalc}) and~(\ref{eq:WbbB}), we deduce that:
\begin{align}\label{eq:Afinal}
\mathbb{A}= e^{-\frac{\kappa}{2}  (1-T)(\alpha-\beta)^2} \,\,  D\left[\sqrt{T} \left(\alpha + \Delta \frac{\alpha-\beta}{2} \right) \right] {\cal R}_a  \,D^\dagger\left[\sqrt{T} \left(\beta - \Delta \frac{\alpha-\beta}{2} \right) \right] \, .
\end{align}

\subsection{Computation of the output state in the Schr\"odinger picture}

We now compute the expression of the bipartite output state $\Xi_{AB}^{(\case)}$ of $AB$, $\case=\SB,\GP$, obtained after the application of the above introduced nonlocal gates. 
For the sake of simplicity, we present the analysis for the sole $\SB$ protocol, but analogous procedure can be applied to the $\GP$ case with more cumbersome calculations.
As initial states, we assume $A$ prepared in the qubit ground state $|g\rangle=(|+\rangle+|-\rangle)/\sqrt{2}$ and $B$ in the CV vacuum state $|0\rangle$, while the mediator is considered in a pure-squeezed state $\rho_M=S(r)|0\rangle\langle 0| S^\dagger (r)$, $S(r)=\exp\{ r [(a^\dagger)^2-a^2]/2\}$ being the squeezing operator \cite{NotarnicolaTesi, Olivares2021}. However, we underline that the following construction also holds for any mediator state $\rho_M$.

At first, the hybrid gate $\CD(\alpha')$ in Fig.~\ref{fig:S01-Protocols}(a) creates a DV-CV superposition state between $A$ and $M$:
\begin{align}
\Xi^{\rm (i)}_{AM} &= D\left(\bmsigma_{\! \rm x} \alpha' \right) \, \left( |g\rangle\langle g| \otimes \rho_M \right) \, D^\dagger\left(\bmsigma_{\! \rm x} \alpha' \right) \nonumber \\[1ex]
&= \frac12 \Bigg\{ |+\rangle\langle+| \otimes D \left(\frac{\alpha}{ G\sqrt{T} }\right) \rho_M \, D^\dagger \left(\frac{\alpha}{ G\sqrt{T} }\right) +
|-\rangle\langle-| \otimes D \left(-\frac{\alpha}{ G\sqrt{T} }\right) \rho_M \,D^\dagger \left(-\frac{\alpha}{ G\sqrt{T} }\right)  \nonumber \\[1ex]
&\hspace{7.cm} + |+\rangle\langle-| \otimes D \left(\frac{\alpha}{ G\sqrt{T} }\right) \rho_M \, D^\dagger \left(-\frac{\alpha}{ G\sqrt{T} }\right) + {\rm h.c.}
\Bigg\} \, .
\end{align}
The mediator is then injected into the channel, modeled as a beam splitter of transmissivity $T\le 1$ associated with the auxiliary bosonic mode $a_\ch$, so that:
\begin{align}
\Xi^{\rm (ii)}_{AM} &= \Tr_{\ch} \left[ U_{\rm BS} \left( \Xi^{\rm (ii)}_{AM}  \otimes |0\rangle_\ch\langle 0| \right)  U^\dagger_{\rm BS} \right] \, ,
\end{align}
which contains terms $\propto  \Tr_{\ch} \left[ U_{\rm BS} \left( D(\pm\alpha/G\sqrt{T}) \rho_M \, D^\dagger(\pm\alpha/G\sqrt{T}) \otimes |0\rangle_\ch\langle 0| \right)  U^\dagger_{\rm BS} \right]$, having the structure of the $\mathbb{A}$ operator~(\ref{eq:Aoperator}). Therefore, we can apply the result of Eq.~(\ref{eq:Afinal}) to find:
\begin{align}
\Xi^{\rm (ii)}_{AM}
&= \frac12 \Bigg\{ |+\rangle\langle+| \otimes D \left(\frac{\alpha}{G}\right) {\cal R}_M \, D^\dagger \left(\frac{\alpha}{G}\right) +
|-\rangle\langle-| \otimes D \left(-\frac{\alpha}{G}\right) {\cal R}_M \,D^\dagger \left(-\frac{\alpha}{G}\right)  \nonumber \\[1ex]
&\hspace{3.cm} + e^{-2\kappa \frac{1-T}{T} \left(\frac{\alpha}{G}\right)^2 } \, |+\rangle\langle-| \otimes D \left(\frac{(1+\Delta)\alpha}{G}\right) {\cal R}_M \, D^\dagger \left(-\frac{(1+\Delta)\alpha}{G}\right) + {\rm h.c.}
\Bigg\} \, ,
\end{align}
with the $\kappa$ and $\Delta$ in~(\ref{eq:KD}), ${\cal V}_{x(p)}={\rm Var}[x_M(p_M)]$, and ${\cal R}_M$ being a Gaussian state with null first moments and covariance matrix:
\begin{align}
{\boldsymbol\Sigma}_M \equiv
\begin{pmatrix}
{\cal W}_x && 0 \\
0 && {\cal W}_p
\end{pmatrix}=
\begin{pmatrix}
T \langle x_M^2\rangle+1-T && 0 \\
0 && T \langle p_M^2\rangle+1-T
\end{pmatrix} \, .
\end{align}

Now, state ${\cal R}_M$ is coupled to $|0\rangle_B$ by QND interaction $U_{MB}(G)=e^{-i G \, x_M p_B/2}$ and eventually measured via homodyne detection of $p_M$. The conditional state, if outcome $\bar{p}$ is obtained, reads:
\begin{align}
\Xi^{\rm (iii)}_{AB}(\bar{p}) &\propto { }_M\!\left\langle \bar{p} \right| \, U_{MB}(G) \left( \Xi^{\rm (ii)}_{AM}  \otimes |0\rangle_B\langle 0| \right)  U_{MB}^\dagger(G) \left|\bar{p} \right\rangle_M\, .
\end{align}
In turn, $\Xi^{\rm (iii)}_{AB}(\bar{p})$ is a linear combination of terms like:
\begin{align}
\mathbb{T}_{\alpha',\beta'} &= { }_M\!\left\langle \bar{p} \right| \, U_{MB}(G) \left(D_M (\alpha') {\cal R}_M \, D^\dagger_M(\beta')  \otimes |0\rangle_B\langle 0| \right)  U_{MB}^\dagger(G) \left|\bar{p} \right\rangle_M \nonumber\\
&= { }_M\!\left\langle \bar{p} \right| \, e^{- i \alpha' (p_M+G p_B)} U_{MB}(G) \left( {\cal R}_M \otimes |0\rangle_B\langle 0| \right)  U_{MB}^\dagger(G) e^{ i \beta' (p_M+G p_B)} \left|\bar{p} \right\rangle_M \nonumber\\
&= e^{-i (\alpha'-\beta') \bar{p}} \, \, D_B(G\alpha')\, \widetilde{{\cal R}}_B(\bar{p}) \, D_B^\dagger(G\beta') \, ,
\end{align}
for $\alpha',\beta'=\pm \alpha/G, \pm  (1+\Delta)\alpha/G$, with
\begin{align}
\widetilde{{\cal R}}_B(\bar{p})&={}_M\!\left\langle \bar{p} \right| U_{MB}(G) \left( {\cal R}_M \otimes |0\rangle_B\langle 0| \right)  U_{MB}^\dagger(G) \left|\bar{p} \right\rangle_M \, .
\end{align}
Notably, $ \widetilde{{\cal R}}_B(\bar{p})$ is a Gaussian state, therefore, using the conditional Gaussian measurement formalism \cite{Serafini2017}, we get:
\begin{align}
 \widetilde{{\cal R}}_B(\bar{p})&=\frac{ e^{- \frac{\bar{p}^2}{2(G^2+{\cal W}_p)} } }{\sqrt{2\pi (G^2+{\cal W}_p)}} \,\, D \left(- i \frac{\bar{y}}{2} \right) \, {\cal R}_B \, D^\dagger \left(- i \frac{\bar{y}}{2} \right)\, ,
\end{align}
with $\bar{y}= G \bar{p}/(G^2+{\cal W}_p)$ and ${\cal R}_B$ being a Gaussian state with null first moments and covariance matrix:
\begin{align}
{\boldsymbol\Sigma}_B =
\begin{pmatrix}
1+G^2 {\cal W}_x  && 0 \\
0 && \frac{{\cal W}_p}{G^2+{\cal W}_p}
\end{pmatrix} \, .
\end{align}
Given these calculations, the conditional state $\Xi^{\rm (iii)}_{AB}(\bar{p})$ is expressible as:
\begin{align}
\Xi^{\rm (iii)}_{AB}(\bar{p})
&= \frac{1}{2 {\rm Prob}(\bar{p})} \frac{ e^{- \frac{\bar{p}^2}{2(G^2+{\cal W}_p)} } }{\sqrt{2\pi (G^2+{\cal W}_p)}} \,\Bigg\{ |+\rangle\langle+| \otimes D(\alpha) D\left(- i \frac{\bar{y}}{2} \right) {\cal R}_B \, D^\dagger\left(- i \frac{\bar{y}}{2} \right) D^\dagger(\alpha) \nonumber \\[1ex]
&\hspace{1.cm}+
|-\rangle\langle-| \otimes  D(-\alpha) D\left(- i \frac{\bar{y}}{2} \right) {\cal R}_B \, D^\dagger\left(- i \frac{\bar{y}}{2} \right) D^\dagger(-\alpha)  \nonumber \\[1ex]
&\hspace{1.cm} + e^{-2\kappa \frac{1-T}{T} \left(\frac{\alpha}{G}\right)^2 } e^{-2i \frac{\alpha}{G} (1+\Delta) \bar{p}} \, |+\rangle\langle-| \otimes D(\alpha(1+\Delta)) \left(- i \frac{\bar{y}}{2} \right) {\cal R}_B \, D^\dagger\left(- i \frac{\bar{y}}{2} \right) D^\dagger(-\alpha(1+\Delta)) + {\rm h.c.}
\Bigg\} \, .
\end{align}

Finally, we rotate the atom by $R_{ \rm x}(\theta)=e^{-i \theta \bmsigma_{\! \rm x}/2}$, $\theta=-2\alpha \bar{p}/G$, namely:
\begin{align}
\Xi^{\rm (iv)}_{AB}(\bar{p}) &= R_{ \rm x}(\theta) \, \Xi^{\rm (iii)}_{AB}(\bar{p})  \,R_{ \rm x}^\dagger (\theta) \nonumber \\
&= \frac{1}{2 {\rm Prob}(\bar{p})} \frac{ e^{- \frac{\bar{p}^2}{2(G^2+{\cal W}_p)} } }{\sqrt{2\pi (G^2+{\cal W}_p)}} \,\Bigg\{ |+\rangle\langle+| \otimes D(\alpha) D\left(- i \frac{\bar{y}}{2} \right) {\cal R}_B \, D^\dagger\left(- i \frac{\bar{y}}{2} \right) D^\dagger(\alpha) \nonumber \\[1ex]
&\hspace{1.cm}+
|-\rangle\langle-| \otimes  D(-\alpha) D\left(- i \frac{\bar{y}}{2} \right) {\cal R}_B \, D^\dagger\left(- i \frac{\bar{y}}{2} \right) D^\dagger(-\alpha)  \nonumber \\[1ex]
&\hspace{1.cm} + e^{-2\kappa \frac{1-T}{T} \left(\frac{\alpha}{G}\right)^2 } e^{-2i \frac{\alpha \Delta  \bar{p} }{G}} \, |+\rangle\langle-| \otimes D(\alpha(1+\Delta)) \left(- i \frac{\bar{y}}{2} \right) {\cal R}_B \, D^\dagger\left(- i \frac{\bar{y}}{2} \right) D^\dagger(-\alpha(1+\Delta)) + {\rm h.c.}
\Bigg\} \, ,
\end{align}
and average over all $\bar{p}$, leading to the output state:
\begin{align}
\Xi_{AB}^{(\SB)} = \int_\mathbb{R} d\bar{p}   \,\, {\rm Prob}(\bar{p})  \, \, \Xi^{\rm (iv)}_{AB}(\bar{p}) \, .
\end{align}
After performing integration over $\bar{p}$, we eventually obtain:
\begin{align}\label{eq:FinalState}
\Xi_{AB}^{(\SB)} &= \frac12 \Bigg\{ |+\rangle_A\langle +| \otimes D_B(\alpha) \rho_\SB  D_B^\dagger(\alpha) +|-\rangle_A\langle -|  \otimes D_B(-\alpha) \rho_\SB  D_B^\dagger(-\alpha) \nonumber \\
& \hspace{4.cm} +e^{-2 \Gamma_\SB \alpha^2} \,\, |+\rangle_A\langle -| \otimes D_B(\alpha) \rho_\SB  D_B^\dagger(-\alpha) + {\rm h.c.} \Bigg\} \, , 
\end{align}
with damping factor
\begin{align}
\Gamma_\SB= \frac{1}{G^2} \left( \frac{1-T}{T} \kappa + {\cal W}_p \, \Delta^2  \right)= \frac{1-T}{G^2} \left(1+ \frac{1-T}{T} \langle p_M^2\rangle \right)= {\rm Var}[{\cal N}_p^{(\SB)}] \, , 
\end{align}
equal to the excess momentum-noise variance in Eq.~(\ref{eq:NoiseSB}), and $\rho_\SB$ being a Gaussian state with null first moments and covariance matrix:
\begin{align}
{\boldsymbol\Sigma}_\SB =
\begin{pmatrix}
1+G^2 {\cal W}_x  && 0 \\
0 && 1
\end{pmatrix} =
\begin{pmatrix}
1+G^2 \left\{T \langle x_M^2\rangle+1-T \right\}  && 0 \\
0 && 1
\end{pmatrix} =
\begin{pmatrix}
1+V_x^{(\SB)}  && 0 \\
0 && 1
\end{pmatrix} \, ,
\end{align}
with the excess position-noise variance $V_x^{(\SB)}  = {\rm Var}[{\cal N}_x^{(\SB)}]$ in Eq.~(\ref{eq:NoiseSB}).

Analogous derivation can be made for the $\GP$ protocol, in which the output state $\Xi_{AB}^{(\GP)}$ takes the same structure ~(\ref{eq:FinalState}), albeit with damping factor and additive quadrature noises:
\begin{align}
\Gamma_\GP= \frac{1-T^2}{T G^2}= {\rm Var}[{\cal N}_p^{(\GP)}] \quad \mbox{and}  \quad V_x^{(\GP)} = \left(\frac{G}{1+T}\right)^2 \left(  T \langle x_M^2\rangle + 1-T^2\right) = {\rm Var}[{\cal N}_x^{(\GP)}] \, ,
\end{align}
as in Eq.~(\ref{eq:NoiseGP}).

\section{Cavity-QED implementation of CD interaction and robustness to experimental imperfections}\label{sec:GateConstr}

\begin{figure*}
\includegraphics[width=0.99\linewidth]{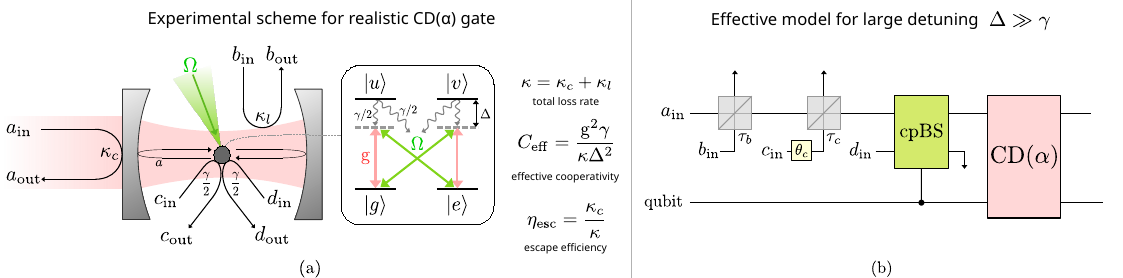}
\caption{(a) Modelization of the cavity QED setup implementing the desired $\CD$ gate in terms of the input-output formalism, consisting of a detuned double-$\Lambda$ atom with external drive $\Omega$. In the large detuning limit $\Delta\gg \gamma$, the system imperfections are described in terms of escape efficiency $\etaesc\le 1$ and effective cooperativity $\Ceff \ge 0$. (b) Effective model of the realistic $\CD$ gate for large detuning in the steady-state regime. Non-unit escape efficiency $\etaesc<1$ and nonzero $\Ceff>0$ introduce noisy operations that precede ideal $\CD(\alpha)$ gate. They first induce standard losses on the signal mode $a_{\rm in}$, associated with transmissivity $\tau_b\approx (1 - 2\etaesc)^2 + 8 \etaesc \Ceff$, $\tau_c \approx 1 - 2\etaesc \Ceff$, and phase-shift $\theta_c\approx \pi + \gamma/2\Delta$. Thereafter, we have a nontrivial controlled-phase beam splitter (cPBS) gate $U_{\rm cpBS}=e^{\bmsigma_{\! \rm x} ( \chi a_{\rm in}^\dagger d_{\rm in} - {\rm h.c.})}$, $\chi=\arccos{(\sqrt{\tau_c})} e^{i\theta_c}$, that jointly couples signal and qubit to the environment, resulting in qubit-controlled losses on $a_{\rm in}$ and pure dephasing on the qubit.}\label{fig:S02-Langevin}
\end{figure*}

The $\CD$ gate required for the proposed protocols is implemented by the cavity QED setup proposed in \cite{Aoki2025, Aoki2026} and schematized in Fig.~\ref{fig:S02-Langevin}(a). We have an optical cavity, coupled to impinging free-space field with rate $\kappa_c\ge0$ and to unwanted loss modes with rate $\kappa_l\ge0$, that contains a detuned double-$\Lambda$ atom, namely with two degenerate ground $|g(e)\rangle$ and excited states $|u(v)\rangle$. 
The vertical atomic transitions $|g(e)\rangle \leftrightarrow |u(v)\rangle$ are coupled to the internal cavity mode $a$ by Jaynes-Cummings interaction of gain ${\rm g}\ge0$, while the diagonal ones $|g(e)\rangle \leftrightarrow |v(u)\rangle$ are controlled by two external $\sigma_+$- and $\sigma_-$-polarized driving laser fields at a tunable Rabi frequency $\Omega \in \mathbb{C}$. Spontaneous emission of overall rate $\gamma$ occurs from $|u(v)\rangle$ to both ground states with equal splitting ratio $r_{g}=r_{e}=1/2$.
Ref.s~\cite{Aoki2025, Aoki2026} show that the target unitary $\CD(\alpha)$ is obtained in the limit of large atom-cavity detuning $\Delta=\omega_a-\omega_c \gg 1$ for a lossless cavity and negligible spontaneous emission, $\kappa_l=\gamma=0$. However, while the presence of nonzero $\kappa_l>0$ has been further discussed, a detailed analysis of the impact of spontaneous emission is still missing.

In this Section, we provide a comprehensive theoretical description for the present system within the framework of the input-output formalism, addressing the fully realistic case $\kappa_l, \gamma>0$. 
We start by introducing the Hamiltonian of the cavity QED system in Fig.~\ref{fig:S02-Langevin}(a):
\begin{align}
H_0= \omega_c \, a^\dagger a + \omega_a \, ( \bmsigma_{uu} +\bmsigma_{vv} ) + {\rm g} \left[( \bmsigma_{ug} +\bmsigma_{ve} )\, a + {\rm h.c.} \right]  + \left[ \Omega \, e^{-i \omega_d t} ( \bmsigma_{vg} +\bmsigma_{ue} ) + {\rm h.c.} \right]\, ,
\end{align}
where $\omega_{\rm k}$, ${\rm k}= c,a,d$, are the cavity mode frequency, the atomic transition frequency and the driving laser frequency, respectively.
For the sake of convenience, we move to the reference frame rotating at frequency $\omega_c-\chi$, where $\chi=(\sqrt{\Delta^2+4 {\rm g}^2}-\Delta)/2 \approx {\rm g}^2/\Delta$ is the dispersive phase shift. That is, we apply the unitary transformation $U_\chi(t)=e^{i (\omega_c-\chi) t (a^\dagger a+ \bmsigma_{uu} +\bmsigma_{vv})}$ and obtain:
\begin{align}
H(t) &=  U_\chi(t) \, H_0 U_\chi^\dagger(t) + i \, U_\chi(t)\, \frac{d U_\chi^\dagger (t)}{dt}  \nonumber \\[1ex]
&= \chi  a^\dagger a + (\Delta+\chi) \, ( \bmsigma_{uu} +\bmsigma_{vv} )  +\left[ {\rm g}  \,( \bmsigma_{ug} +\bmsigma_{ve} ) \, a + \Omega \, e^{-i \delta t} ( \bmsigma_{vg} +\bmsigma_{ue} ) + {\rm h.c.} \right]\, ,
\end{align}
where
\begin{align}
\Delta= \omega_a-\omega_c \quad \mbox{and} \quad \delta=\omega_d-\omega_c+\chi
\end{align}
are the atom-cavity detuning and the driving laser phase shift, respectively. Without loss of generality, in the following we will fix $\delta=0$ by properly choosing the laser frequency $\omega_d$, which makes the Hamiltonian $H(t)$ time-independent. 

We now describe the cavity QED leakages by introducing input-output bosonic modes: interaction with the environment at time $t$ is associated with temporal modes $\{a_t\}_t$ and $\{b_t\}_t$, $[a_t, a_s]=[b_t, b_s]=\delta(t-s)$ for the coupling and unwanted cavity losses, respectively, while $\{c_t\}_t$ and $\{d_t\}_t$ account for spontaneous emission associated with vertical and diagonal transitions, separately \cite{Breuer2002}. We need a separate description for the two atom decays, as the diagonal decays $|u\rangle \to |e\rangle$ and $|v\rangle \to |g\rangle$ induce an effective interaction between the two ground levels, with transitions $|g\rangle \leftrightarrow |e\rangle$ mediated by excitations to the corresponding vertical level and subsequent spontaneous emission towards the opposite ground state. The system-environment interaction Hamiltonian at time $t$ then reads $H_{\rm int}(t)= i\sqrt{\kappa_c} (a_t a^\dagger - a_t^\dagger a) +  i\sqrt{\kappa_l} (b_t a^\dagger - b_t^\dagger a) +i\sqrt{\gamma/2} \, [c_t (\bmsigma_{ug}+\bmsigma_{ve}) - c_t^\dagger  (\bmsigma_{gu}+\bmsigma_{ev})] +i\sqrt{\gamma/2}\, [d_t (\bmsigma_{ue}+\bmsigma_{vg}) - d_t^\dagger  (\bmsigma_{gv}+\bmsigma_{eu})]$, so that $\dot{a}_s= i \, [H_{\rm int}(t), a_s]= -\sqrt{\kappa_c} \delta(t-s) a$, with solution $a_s(t)= a_s(0) - \sqrt{\kappa_c} \Theta(t-s) a$, where $\Theta(x)$ is the Heaviside Theta function, defined by $\Theta(x)=1$ for $x>0$, $\Theta(x)=0$ for $x<0$, and $\Theta(0)=1/2$. Analogous results are obtained also for the other additional modes.
In turn, by defining the input-output operators $a_{\rm out}=a_t(t+\Delta t)$, $\Delta t\ll 1$, and $a_{\rm in}=a_t(0)$, we derive the boundary conditions at each time $t$ \cite{Collett1984, Wiseman2009, NotarnicolaOPO}:
\begin{align}\label{eq:BC}
a_{\rm out}&= a_{\rm in} - \sqrt{\kappa_c} \, a \, , \hspace{2.2cm} b_{\rm out}=b_{\rm in} - \sqrt{\kappa_l} \, a \, , \nonumber \\
c_{\rm out}&= c_{\rm in} - \sqrt{\frac{\gamma}{2}} \, (\bmsigma_{gu}+\bmsigma_{ev})\,  , \qquad
d_{\rm out}= d_{\rm in} - \sqrt{\frac{\gamma}{2}} \, (\bmsigma_{gv}+\bmsigma_{eu}) \, ,
\end{align}
while $a_t(t)= a_{\rm in} - \sqrt{\kappa_c} a/2$, $b_t(t)=b_{\rm in} - \sqrt{\kappa_l} a/2$, $c_t(t)=  c_{\rm in} - \sqrt{\gamma/2} (\bmsigma_{gu}+\bmsigma_{ev})/2$ and  $d_t(t)=  d_{\rm in} - \sqrt{\gamma/2} (\bmsigma_{gv}+\bmsigma_{eu})/2$.
The corresponding Langevin equation for the cavity mode is found as:
\begin{align}
\dot{a}(t)&= i \, [H(t)+H_{\rm int}(t), a] =- i \chi  a - i {\rm g} (\bmsigma_{gu}+\bmsigma_{ev}) + \sqrt{\kappa_c} a_t + \sqrt{\kappa_l}b_t \nonumber \\[1ex]
&=- i \chi  a - i {\rm g} (\bmsigma_{gu}+\bmsigma_{ev}) -\frac{\kappa}{2} \, a+ \sqrt{\kappa_c} a_{\rm in} + \sqrt{\kappa_l}b_{\rm in} 
\end{align}
$\kappa=\kappa_c+\kappa_l$, while for the atom operator $\bmsigma_{gu}$:
\begin{align}
\dot{\bmsigma}_{gu}(t)&= i \, [H(t)+H_{\rm int}(t), \bmsigma_{gu}]  \nonumber \\
&=- i (\Delta+\chi) \bmsigma_{gu} + (\bmsigma_{uu}-\bmsigma_{gg}) \left( i {\rm g} a + \frac{\gamma}{4} \bmsigma_{gu} - \sqrt{\frac{\gamma}{2}} c_{\rm in} \right) \nonumber \\[1ex]
& \hspace{4cm} - \bmsigma_{ge} \left(i \Omega + \frac{\gamma}{4} \bmsigma_{eu} - \sqrt{\frac{\gamma}{2}} d_{\rm in} \right) + \bmsigma_{vu} \left(  \frac{\gamma}{4} \bmsigma_{gv} - \sqrt{\frac{\gamma}{2}} d_{\rm in}\right) \nonumber \\[1.5ex]
& \approx - i (\Delta+\chi) \bmsigma_{gu} -\bmsigma_{gg} \left( i {\rm g} a + \frac{\gamma}{2} \bmsigma_{gu} - \sqrt{\frac{\gamma}{2}} c_{\rm in} \right) - \bmsigma_{ge} \left(i \Omega - \sqrt{\frac{\gamma}{2}} d_{\rm in} \right) \, ,
\end{align}
where we neglected the terms $\bmsigma_{uu},\bmsigma_{vu} \approx 0$ assuming the large detuning limit $\Delta \gg \gamma$, where the excited states are weakly populated thanks to spontaneous emission. In turn, at steady-state the atom, if largely detuned, effectively realizes a qubit in the $\{|g\rangle, |e\rangle\}$ subspace. Analogously, we have:
\begin{align}
\dot{\bmsigma}_{ev}(t) \approx - i (\Delta+\chi) \bmsigma_{ev} -\bmsigma_{ee} \left( i {\rm g} a + \frac{\gamma}{2} \bmsigma_{ev} - \sqrt{\frac{\gamma}{2}} c_{\rm in} \right) - \bmsigma_{eg} \left(i \Omega - \sqrt{\frac{\gamma}{2}} d_{\rm in} \right) \, .
\end{align}

We solve the dynamics in the stationary regime by setting $\dot{a}(t)=0, \dot{\bmsigma}_{gu}(t) =0, \dot{\bmsigma}_{ev}(t) =0$, obtaining the following equation for the cavity mode:
\begin{align}\label{eq:Implicita}
0=- i \chi a + \frac{i {\rm g}}{i(\Delta+\chi) +\frac{\gamma}{2} } \left[ i {\rm g} a - \sqrt{\frac{\gamma}{2}} c_{\rm in} + \bmsigma_{\! \rm x} \left(i \Omega - \sqrt{\frac{\gamma}{2}} d_{\rm in} \right)\right]  -\frac{\kappa}{2} \, a+ \sqrt{\kappa_c} a_{\rm in} + \sqrt{\kappa_l}b_{\rm in} \, ,
\end{align}
$\bmsigma_{\! \rm x}= \bmsigma_{ge}+\bmsigma_{eg}$ being the Pauli x matrix of the effective qubit $\{|g\rangle, |e\rangle\}$. Using~(\ref{eq:BC}), the corresponding input-output transformation for $\Delta \gg \gamma$ becomes:
\begin{align}\label{eq:aout}
a_{\rm out} &\approx \left[ 2 \etaesc (1-\Ceff) -1 \right] a_{\rm in} + 2 \sqrt{\etaesc(1-\etaesc)} (1-\Ceff) b_{\rm in} \nonumber \\[1ex]
&\hspace{3.cm}  - \sqrt{2\etaesc \Ceff} e^{i\phi} c_{\rm in} - \sqrt{2\etaesc \Ceff} e^{i\phi} \bmsigma_{\! \rm x} \, d_{\rm in}  + \bmsigma_{\! \rm x} \alpha \, ,
\end{align}
where
\begin{align}
\etaesc= \frac{\kappa_c}{\kappa} \quad \mbox{and} \quad \Ceff= \frac{{\rm g}^2 \gamma}{\kappa \Delta^2} = C \left( \frac{\gamma}{\Delta}\right)^2 
\end{align}
are the cavity escape efficiency and effective cooperativity in the detuned regime, $C={\rm g}^2/\kappa \gamma$ being the standard atom-cavity cooperativity, while
\begin{align}
\alpha= - 2 i \frac{ {\rm g} \sqrt{\kappa}_c }{\kappa \Delta} \, e^{i\phi} \Omega \quad \mbox{and} \quad \phi= \arctan\left(\frac{\gamma}{2\Delta}\right) \approx \frac{\gamma}{2\Delta} \, .
\end{align}

As derived in \cite{Aoki2025,Aoki2026}, for an ideal cavity, namely $\etaesc=1$, $\gamma=0$, $\Ceff=0$, we perfectly implement the targeted gate $\CD(\alpha)$, whose displacement amplitude $\alpha$ is tunable with the Rabi frequency $\Omega$ of the external drive. On the other hand, in the realistic conditions $\etaesc<1$, $\gamma>0$ and $\Ceff>0$ the system imperfections introduce decoherence, that can be described by the effective model in Fig.~\ref{fig:S02-Langevin}(b).
First, the input optical mode $a_{\rm in}$ undergoes standard losses due to cavity leakage and vertical spontaneous emission $|u\rangle \to |g\rangle$ and $|v\rangle \to |e\rangle$, modeled as beam splitters with transmissivity and phase shift
\begin{subequations}\label{eq:Param}
\begin{align}
\tau_b&\approx (1 - 2\etaesc)^2 + 8 \etaesc \Ceff \, , \qquad \theta_b=0 \, , \\[1ex]
\tau_c &\approx 1 - 2\etaesc \Ceff \, , \hspace{2.22cm} \theta_c \approx \pi + \gamma/2\Delta \, . 
\end{align}
\end{subequations}
Thereafter, we have a nontrivial controlled-phase beam splitter (cpBS) gate \cite{cPBS}:
\begin{align}
U_{\rm cpBS}=e^{\bmsigma_{\! \rm x} ( \chi a_{\rm in}^\dagger d_{\rm in} - {\rm h.c.})} \, , \qquad \chi=\arccos{(\sqrt{\tau_c})} e^{i\theta_c} \, ,
\end{align}
of transmissivity and phase shift again equal to $\tau_c,\theta_c$. Unlike the previous optical losses, this gate jointly couples signal mode and qubit to the environment, resulting in qubit-controlled losses on $a_{\rm in}$, proportional to $\bmsigma_{\! \rm x} d_{\rm in}$, or, equivalently, pure dephasing on the qubit state. The last operation is the ideal gate $\CD(\alpha)$, where, now, the target amplitude is achieved by setting $\Omega=e^{-i \phi} \alpha    \kappa\Delta/2 g \sqrt{\kappa_c}$. As a result, the desired atom-light entangling gate is degraded by the optical losses, that acts linearly on the signal mode, and the qubit pure dephasing, being a nonlinear physical process that exponentially reduces coherence in the qubit subspace \cite{Park2018,Morea2023}.

The quantum circuit in Fig.~\ref{fig:S02-Langevin}(b) allows to further construct the mode-qubit operator transformations in the Heisenberg picture. For the CV side, Eq.~(\ref{eq:aout}) directly implies that for $\alpha\ge 0$:
\begin{subequations}
\begin{align}
x' &= \sqrt{\tau_b}  \tau_c \, x + \sqrt{1-\tau_b}  \tau_c \, x_{b_{\rm in}}  + \sqrt{\tau_c(1-\tau_c)} \left( \cos\theta_c \, x_{c_{\rm in}} - \sin\theta_c \, p_{c_{\rm in}} \right)\nonumber \\[1ex]
&\hspace{7.5cm} + \sqrt{1-\tau_c} \bmsigma_{\! \rm x} \left( \cos\theta_c \, x_{d_{\rm in}} - \sin \theta_c \, p_{d_{\rm in}} \right) + 2 \bmsigma_{\! \rm x} \alpha \, , \\[3ex]
p' &= \sqrt{\tau_b}  \tau_c \, p + \sqrt{1-\tau_b}  \tau_c \, p_{b_{\rm in}}  + \sqrt{\tau_c(1-\tau_c)} \left( \cos\theta_c \, p_{c_{\rm in}} + \sin\theta_c \, x_{c_{\rm in}} \right)\nonumber \\[1ex]
&\hspace{7.5cm} + \sqrt{1-\tau_c} \bmsigma_{\! \rm x} \left( \cos\theta_c \, p_{d_{\rm in}} + \sin \theta_c \, x_{d_{\rm in}} \right)  \, ,
\end{align}
\end{subequations}
for the parameters~(\ref{eq:Param}), where we defined $x(x')=a_{\rm in (out)} + a_{\rm in (out)}^\dagger$, $p(p')=i(a_{\rm in (out)}^\dagger - a_{\rm in (out)})$.

On the DV side, we have $\bmsigma_{\! \rm x}'=\bmsigma_{\! \rm x}$, as all the involved operations commute with $\bmsigma_{\! \rm x}$, whilst tackling the coherence term $\bmsigma_{\pm}$ requires more careful approach. To this aim, it is convenient to re-express the gates product $\CD(\alpha) U_{\rm cpBS}$ as $\CD(\alpha) \, U_{\rm cpBS}  = \bmsigma_{\! \rm x}^{a^\dagger a} \, D_a(\alpha) U_{ad}^{(\rm BS)} \, \bmsigma_{\! \rm x}^{a^\dagger a}$, where $\bmsigma_{\! \rm x}^{a^\dagger a}$ is the dispersive gate \cite{NotarnicolaCat}, $a^\dagger a$ being the photon-number operator of the signal mode, while $U_{ad}^{(\rm BS)} (\tau_c)=e^{\chi a^\dagger d_{\rm in} - {\rm h.c.}}$, $\chi=\arccos{(\sqrt{\tau_c})} e^{i\theta_c}$, is the standard beam-splitter unitary between the signal mode $a$ and the lossy mode $d_{\rm in}$. Accordingly, the global unitary operation associated with the scheme in Fig.~\ref{fig:S02-Langevin}(b) can be decomposed as:
\begin{align}
{\bf U} &= \CD(\alpha) \, U_{\rm cpBS} \, U_{ac}^{(\rm BS)} (\tau_c) \, U_{ab}^{(\rm BS)}(\tau_b) =  \bmsigma_{\! \rm x}^{a^\dagger a} \, D_a(\alpha) \,U_{ad}^{(\rm BS)}  (\tau_c)\, \bmsigma_{\! \rm x}^{a^\dagger a} \, U_{ac}^{(\rm BS)} (\tau_c) \, U_{ab}^{(\rm BS)}(\tau_b) \,.
\end{align}
In this perspective, we need to apply the above transformations to the system operators sequentially, from the right to the left. To begin with, we transform the optical mode $a_{\rm in}$ under the first two beam splitters to get $\tilde{a}= \sqrt{\tau_b \tau_c} a_{\rm in} + \sqrt{\tau_c (1-\tau_b)} b_{\rm in} + \sqrt{1-\tau_c} e^{i\theta_c} c_{\rm in}$, so that the qubit coherence operator is mapped to $\bmsigma_{\pm} \to  \bmsigma_{\! \rm x}^{\tilde{a}^\dagger \tilde{a}} \, \bmsigma_{\pm} \, \bmsigma_{\! \rm x}^{\tilde{a}^\dagger \tilde{a}}$.
Thereafter, we apply $\bmsigma_{\! \rm x}^{\tilde{a}^\dagger \tilde{a}}$, $U_{ad}^{(\rm BS)}$ and displacement $D_a(\alpha)$ to $\tilde{a}$, obtaining $\tilde{a} \to \sqrt{\tau_c} \bmsigma_{\! \rm x} \tilde{a}+ \sqrt{1-\tau_c} e^{i\theta_c} d_{\rm in} + \alpha$. Finally, we perform the second dispersive gate, making the qubit evolve as:
\begin{align}
\bmsigma_{\pm}'= {\cal U}^\dagger \bmsigma_{\pm} {\cal U} \, ,
\end{align}
with
\begin{align}
\mathcal{U} &= \bmsigma_{\! \rm x}^{\tilde{a}^\dagger \tilde{a}} \, \times \, \bmsigma_{\! \rm x}^{\left( \sqrt{\tau_c} \bmsigma_{\! \rm x} \tilde{a}+ \sqrt{1-\tau_c} e^{i\theta_c} d_{\rm in} + \alpha \right)^\dagger \left( \sqrt{\tau_c} \bmsigma_{\! \rm x} \tilde{a}+ \sqrt{1-\tau_c} e^{i\theta_c} d_{\rm in} + \alpha \right)} \nonumber \\
&= e^{\ln(\bmsigma_{\! \rm x}) A^\dagger A} \, \times \, e^{\ln(\bmsigma_{\! \rm x})\left[ \tau_c A^\dagger A + (1-\tau_c) B^\dagger B + \sqrt{\tau_c(1-\tau_c)} \bmsigma_{\! \rm x} (A^\dagger B + A B^\dagger) \right] } \, ,
\end{align}
where we introduced operators $A=\tilde{a}$ and $B=d_{\rm in}e^{i\theta_c} + \alpha (1-\tau_c)^{-1/2}$, $[A,B]=0$. To find a closed expression, we merge the two exponents into a single one by exploiting the metaplectic-group homomorphism property $e^{{\bf a}^\dagger M_1 {\bf a}} e^{{\bf a}^\dagger M_2 {\bf a}} = e^{{\bf a}^\dagger M {\bf a}}$, ${\bf a}= (A,B)^{\sf T}$, with $e^M= e^{M_1} e^{M_2}$ \cite{Metaplectic1, Metaplectic2}.
In our case, we have:
\begin{align}
M_1= \ln(\bmsigma_{\! \rm x}) \begin{pmatrix} 1 && 0 \\ 0 && 0 \end{pmatrix} \quad \mbox{and} \quad
M_2= \ln(\bmsigma_{\! \rm x}) \begin{pmatrix} \tau_c && \sqrt{\tau_c(1-\tau_c)} \bmsigma_{\! \rm x} \\ \sqrt{\tau_c(1-\tau_c)} \bmsigma_{\! \rm x}&& 1-\tau_c \end{pmatrix} \, ,
\end{align}
$M_1$ being diagonal, implying that:
\begin{align}
e^{M_1}=  \begin{pmatrix} e^{\ln(\bmsigma_{\! \rm x})} && 0 \\ 0 && e^{0} \end{pmatrix} =  \begin{pmatrix} \bmsigma_{\! \rm x} && 0 \\ 0 && 1 \end{pmatrix}\, .
\end{align}
Instead, we note that $M_2$ takes the form $M_2=\ln(\bmsigma_{\! \rm x}) \mathbb{P}$, $\mathbb{P}^2=\mathbb{P}$ being a projector operator, therefore:
\begin{align}
e^{M_2}&= \sum_{n=0}^\infty \frac{M_2^n}{n!} = \Id_2 + \mathbb{P} \sum_{n=1}^\infty \frac{\left(\ln(\bmsigma_{\! \rm x})\right)^n}{n!} = \Id_2 + \mathbb{P} (\bmsigma_{\! \rm x} - 1) \nonumber \\[1ex]
&=\begin{pmatrix} 1+\tau_c (\bmsigma_{\! \rm x} - 1) &&\sqrt{\tau_c(1-\tau_c)} (1-\bmsigma_{\! \rm x}) \\ \sqrt{\tau_c(1-\tau_c)} (1-\bmsigma_{\! \rm x}) && 1+(1-\tau_c) (\bmsigma_{\! \rm x} - 1) \end{pmatrix}\, ,
\end{align}
and, consequently,
\begin{align}
e^M= e^{M_1} e^{M_2}=\begin{pmatrix} \bmsigma_{\! \rm x}+\tau_c (1-\bmsigma_{\! \rm x}) &&\sqrt{\tau_c(1-\tau_c)} (\bmsigma_{\! \rm x}-1) \\ -\sqrt{\tau_c(1-\tau_c)} (\bmsigma_{\! \rm x}-1) && \bmsigma_{\! \rm x}+\tau_c (1-\bmsigma_{\! \rm x}) \end{pmatrix}\, ,
\end{align}
with equal diagonal elements and $\pi$-shifted off-diagonal ones. 
Finally, we need to perform the matrix logarithm to retrieve $M$. To do so, we consider the two $\bmsigma_{\! \rm x}$ eigenspaces separately. In the eigenspace $\bmsigma_{\! \rm x}=+1$, we have $e^M=\Id_2$, that is $M=0$, while in the opposite eigenspace  $\bmsigma_{\! \rm x}=-1$, $e^M$ is a rotation matrix of angle $\Theta=\arccos(2\tau_c-1)=2\arccos(\sqrt{\tau_c})$, thus:
\begin{align}
M= \Theta \begin{pmatrix} 0 && 1 \\ -1 && 0 \end{pmatrix} \quad \mbox{ in the $\bmsigma_{\! \rm x}=-1$ eigenspace} \, .
\end{align}
We conclude that:
\begin{align}
M= (1- \bmsigma_{\! \rm x} ) \arccos(\sqrt{\tau_c}) \begin{pmatrix} 0 && 1 \\ -1 && 0 \end{pmatrix} \, ,
\end{align}
and
\begin{align}
\mathcal{U} &= e^{{\bf a}^\dagger M {\bf a}} = e^{ (1- \bmsigma_{\! \rm x} ) \arccos(\sqrt{\tau_c}) \left[A^\dagger B - A B^\dagger \right]} \nonumber \\[1ex]
&= \exp\left\{ - i (1- \bmsigma_{\! \rm x} ) \arccos(\sqrt{\tau_c}) \left[ -\frac{ x_{\tilde{a}} x_{d_{\rm in}} +p_{\tilde{a}} p_{d_{\rm in}} }{2} \sin\theta_c - \frac{ x_{\tilde{a}} p_{d_{\rm in}} +p_{\tilde{a}} x_{d_{\rm in}} }{2} \cos\theta_c + \frac{\alpha}{\sqrt{1-\tau_c}} p_{\tilde{a}} \right]\right\}\, .
\end{align}
In turn, the qubit coherence is transformed as:
\begin{align}
\bmsigma_\pm'= \bmsigma_\pm \, \exp\left\{ 2i \arccos(\sqrt{\tau_c}) \left[ -\frac{ x_{\tilde{a}} x_{d_{\rm in}} +p_{\tilde{a}} p_{d_{\rm in}} }{2} \sin\theta_c - \frac{ x_{\tilde{a}} p_{d_{\rm in}} +p_{\tilde{a}} x_{d_{\rm in}} }{2} \cos\theta_c + \frac{\alpha}{\sqrt{1-\tau_c}} p_{\tilde{a}} \right]\right\}\, .
\end{align}

\subsection{Summing things up}
In summary, the Heisenberg transformations for realistic implementations of the Rabi gate reads:
\begin{align}
\begin{cases}
\bmsigma_{\! \rm x}'=\bmsigma_{\! \rm x} \,, \qquad
\bmsigma_{\pm}'= \bmsigma_{\pm} \, e^{2i \arccos(\sqrt{\tau_c}) \left\{  \sqrt{\tau_b \tau_c}\left[ \left(\frac{\alpha}{\sqrt{1-\tau_c}} - \mathbb{S}_p \right) p -\mathbb{S}_x \, x  \right] + \mathbb{S}_\pm \right\} } \, , \\[1ex]
x' = \sqrt{\tau_b} \tau_c \, x +  2 \bmsigma_{\! \rm x} \alpha + \mathbb{Q}_x \, , \\[1ex]
p'= \sqrt{\tau_b} \tau_c \, p  + \mathbb{Q}_p \, , \\
\end{cases}
\end{align} 
with excess noise operators:
\begin{align}\label{eq:operatorsS}
\mathbb{S}_x &= \frac{p_{d_{\rm in}} \cos\theta_c+x_{d_{\rm in}} \sin \theta_c}{2}  \, , \qquad
\mathbb{S}_p = \frac{ x_{d_{\rm in}} \cos\theta_c + p_{d_{\rm in}} \sin \theta_c}{2}  \, ,\qquad
\mathbb{S}_\pm= \mathbb{R}_p  \left(\frac{\alpha}{\sqrt{1-\tau_c}} - \mathbb{S}_p \right) -\mathbb{R}_x \, \mathbb{S}_x\, , \nonumber \\[1ex]
\mathbb{Q}_x &= \sqrt{\tau_c} \, \mathbb{R}_x  + \sqrt{1-\tau_c} \bmsigma_{\! \rm x} \left( \cos\theta_c \, x_{d_{\rm in}} - \sin \theta_c \, p_{d_{\rm in}} \right) \,, \qquad
\mathbb{Q}_p =\sqrt{\tau_c} \, \mathbb{R}_p  + \sqrt{1-\tau_c} \bmsigma_{\! \rm x} \left( \cos\theta_c \, p_{d_{\rm in}} + \sin \theta_c \, x_{d_{\rm in}} \right) \,,
\end{align}
and
\begin{align}
\mathbb{R}_x &=  \sqrt{\tau_c (1-\tau_b)} x_{b_{\rm in}} + \sqrt{1-\tau_c} (\cos\theta_c x_{c_{\rm in}} -\sin\theta_c p_{c_{\rm in}} ) \, , \nonumber  \\[1ex]
\mathbb{R}_p &= \sqrt{\tau_c (1-\tau_b)} p_{b_{\rm in}} + \sqrt{1-\tau_c} (\cos\theta_c p_{c_{\rm in}} +\sin\theta_c x_{c_{\rm in}} ) 
\, .
\end{align}
Unlike the ideal unitary $\CD(\alpha)$, nonzero spontaneous emission makes $\bmsigma_{\pm}$ depend on both the optical quadratures $x,p$, breaking the phase sensitivity of the gate. However, in the limits $\tau_{b(c)}\to 1$,  the noise operators $\mathbb{Q}_{x(p)}$ vanish and $\arccos(\sqrt{\tau_c})\approx \sqrt{1-\tau_c} \to 0$. In turn, only the term proportional to $\arccos(\sqrt{\tau_c})/\sqrt{1-\tau_c} \approx 1$ survives, thus restoring phase sensitivity and making $\bmsigma_\pm'$ re-approach the ideal transformation~(\ref{eq:CDGate}), namely $\bmsigma_\pm'= \bmsigma_\pm e^{2i\alpha p}$. 

Furthermore, by applying the previous realistic gate to the nonlocal schemes in Fig.~\ref{fig:S01-Protocols}, the overall transformation still takes the form~(\ref{eq:NonLocalGate}) for both the $\SB$ and $\GP$ cases, albeit with the more cumbersome noise operators. For the $\SB$ protocols, we have:
\begin{align}\label{eq:NoiseSBreal}
{\cal N}_x^{(\SB)}&= G  \left( \sqrt{\tau_b T} \tau_c \,  x_M + \sqrt{1-T} x_\ch + \sqrt{T} \,\mathbb{Q}_x \right) \,, \nonumber \\[1ex]
{\cal N}_p^{(\SB)}&= \frac{1}{G} \left\{ \left[\frac{\arccos(\sqrt{\tau_c})}{\sqrt{(1-\tau_c)}} \left( 1-\frac{G\sqrt{T(1-\tau_c)} \mathbb{S}_p}{\alpha} \right) - T \sqrt{\tau_c}\right] \sqrt{\frac{\tau_b \tau_c}{T}}  \, p_M - \sqrt{T} \mathbb{Q}_p - \sqrt{1-T}   p_\ch \right\} \nonumber \\[1ex]
& \hspace{6cm}+ \frac{\arccos(\sqrt{\tau_c})}{\alpha} \Bigg( \mathbb{S}_\pm - \sqrt{\tau_b \tau_c} \, \mathbb{S}_x \, x_M\Bigg)   \, .
\end{align}
On the contrary, the $\GP$ scheme first requires to re-define the displacement amplitudes in Fig.~\ref{fig:S01-Protocols}(b) as:
\begin{align}
\alpha'&= \frac{\sqrt{1-\tau_c}}{\arccos(\sqrt{\tau_c})} \, \frac{\sqrt{\tau_c T} \alpha}{G} \, , \nonumber \\
\alpha''&=-\frac{\sqrt{1-\tau_c}}{\arccos(\sqrt{\tau_c})} \, \frac{ \alpha}{G\sqrt{\tau_b \tau_c T}} \, , \nonumber \\
\gamma&= \frac{G \sqrt{\tau_b \tau_c T}}{2 (1-\tau_b \tau_c^2 T^2)} \left(\frac{\arccos(\sqrt{\tau_c})}{\sqrt{1-\tau_c}} - \sqrt{\tau_c} T \right) \, ,
\end{align}
for which the noise operators become:
\begin{align}\label{eq:NoiseGPreal}
{\cal N}_x^{(\GP)}&=  \sqrt{\tau_b T} \left(G-2 \gamma \tau_c^2 \sqrt{\tau_b T}\right) x_M + \sqrt{T} \left(G-2\gamma  \sqrt{\tau_b T} \tau_c \right) \mathbb{Q}_{x,1} \nonumber \\[1ex]
& \hspace{1.cm} -2\gamma \, \mathbb{Q}_{x,2} +\sqrt{1-T} \left(G-2\gamma  \sqrt{\tau_b T} \tau_c \right) x_{\ch,1} - 2\gamma \sqrt{(1-T)\tau_b} \tau_c x_{\ch,2} \, ,\nonumber \\[1ex]
{\cal N}_p^{(\GP)}&=  p_B \left(\frac{\arccos(\sqrt{\tau_c}) G \sqrt{T \tau_b \tau_c}}{\alpha} \, \mathbb{S}_{p,2}\right) - p_M \, \frac{\arccos(\sqrt{\tau_c}) \sqrt{\tau_b \tau_c}}{\alpha} \left(\mathbb{S}_{p,1}+ T \sqrt{\tau_b} \tau_c \, \mathbb{S}_{p,2}\right) \nonumber \\[1ex]
& \hspace{1cm} -\left(p_{\ch,1}+\frac{p_{\ch,2} }{\sqrt{T}}\right) \left(\frac{1}{G}+\frac{\arccos(\sqrt{\tau_c}) \sqrt{T \tau_b \tau_c}}{\alpha } \, \mathbb{S}_{p,2}\right) -\frac{ \sqrt{T}}{G} \mathbb{Q}_{p,1} \nonumber \\[1ex]
& \hspace{1cm}-\frac{ 2\tau_c T^{3/2}\sqrt{\tau_b(1-\tau_c)} }{G} \, \bmsigma_{\! \rm x} \mathbb{S}_{x,2}   + \frac{\arccos(\sqrt{\tau_c})}{\alpha} \Bigg\{ \mathbb{S}_{\pm,1} + \mathbb{S}_{\pm,2}  -\sqrt{\tau_b \tau_c} \Bigg[T ( \mathbb{Q}_{p,1} \mathbb{S}_{p,2} + \mathbb{Q}_{x,1} \mathbb{S}_{x,2} ) \nonumber \\[1ex]
& \hspace{5.cm}+x_M \left(\mathbb{S}_{x,1} +T \sqrt{\tau_b} \tau_c \mathbb{S}_{x,2} \right)+\mathbb{S}_{x,2}  \sqrt{1-T} \left(\sqrt{T} x_{\ch,1}+x_{\ch,2}\right)\Bigg]
\Bigg\} \, .
\end{align}
Notably, now ${\cal N}_p^{(\GP)}$ depends on the momentum-like quadrature $p_M$ of the mediator, unlike the ideal case~(\ref{eq:NoiseGP}), and also on the signal quadrature $p_B$, which makes the gate realization imperfect and induces further decoherence on the resulting state $\Xi_{AB}^{(\GP)}$. Moreover, in both $\case=\SB,\GP$ schemes, the nonzero spontaneous emission makes ${\cal N}_p^{(\case)}$ also depend on the position-like operators of both mediator and internal cavity noise modes. The ideal transformation is retrieved in the limits $\tau_{b(c)}\to 1$.

\section{Gate characterization via remote-state preparation}\label{sec:GateConstr}

As discussed in the main text, we perform the nonlocal-gates characterization by addressing the quantum features of the output state $\Xi_{AB}^{(\case)}$, obtained if $A$ and $B$ are initialized in the qubit ground state $|g\rangle=(|+\rangle+|-\rangle)/\sqrt{2}$ and oscillator vacuum $|0\rangle$, equal to:
\begin{align}\label{eq:NonLocalBipartiteState}
\Xi_{AB}^{(\case)}=& \frac12 \Bigg\{ |+\rangle_A\langle +| \otimes D_B(\alpha) \rho_\case  D_B^\dagger(\alpha) +|-\rangle_A\langle -|  \otimes D_B(-\alpha) \rho_\case  D_B^\dagger(-\alpha) \nonumber \\
&\hspace{4cm}+ e^{-2 \Gamma_\case \alpha^2}\left(  |+\rangle_A\langle -| \otimes D_B(\alpha) \rho_\case  D_B^\dagger(-\alpha) + {\rm h.c.} \right) \Bigg\} \, , \qquad \case=\SB,\GP \, ,
\end{align}
where $\Gamma_\case= {\rm Var}[{\cal N}_p^{(\case)}]$ and $\rho_\case$ being a Gaussian (squeezed-thermal) state with null first moments and covariance matrix:
\begin{align}
\boldsymbol\Sigma_B=
\begin{pmatrix}
1+ V_x & 0 \\
0 & 1
\end{pmatrix} \, ,
\qquad V_x={\rm Var}[{\cal N}_x^{(\case)}]\, .
\end{align}
The noise operators are reported in Eq.s~(\ref{eq:NoiseSB}) and~(\ref{eq:NoiseGP}) for the ideal local $\CD$ gates, and in~(\ref{eq:NoiseSBreal}) and~(\ref{eq:NoiseGPreal})  for the realistic cavity-QED-based noisy implementation. In particular, we consider conditional remote-state preparation on both systems $A,B$ induced by suitable measurement on the opposite subsystem, as discussed in the following.

\subsection{Remote CV cat-state preparation by qubit measurement}\label{sec:CatState}

\begin{figure*}
\includegraphics[width=0.99\linewidth]{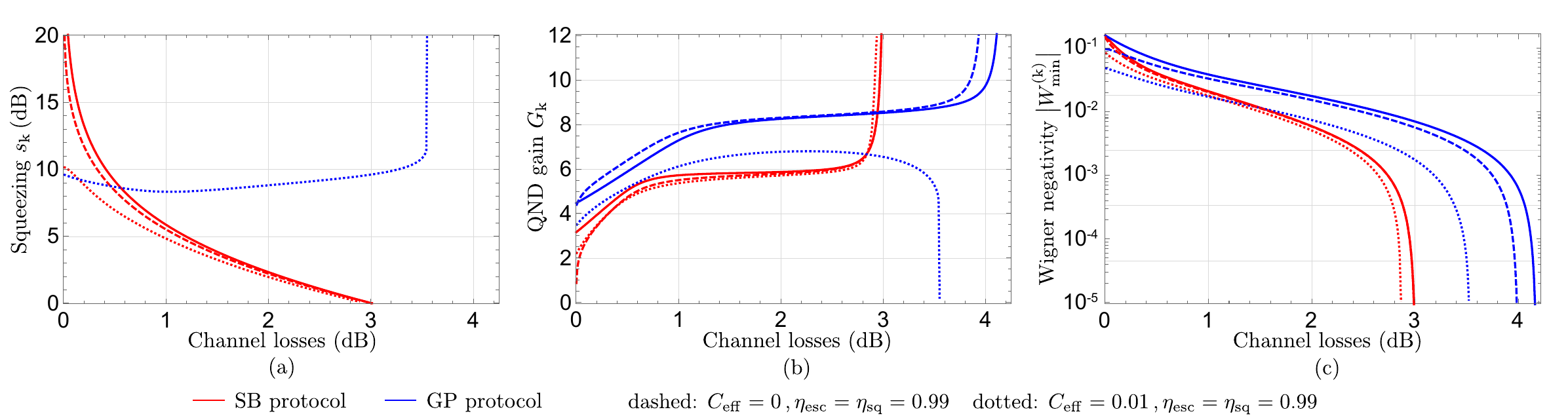}
\caption{(a) Optimized squeezing parameter $s_\case$ and (b) QND gain $G_\case$ for the $\case=\SB,\GP$ protocols as a function of the channel losses, equal to $-10\log_{10}(T)$ dB. Solid lines refer to ideal realization of the $\CD$ gate ($\Ceff=0, \etaesc=1$), while dashed and dotted ones correspond to cases $\Ceff=0, \etaesc<1$ and $\Ceff>0, \etaesc<1$, respectively.  For the $\GP$ protocol, we have $s_\GP \to 0$ in the presence of zero effective cooperativity $\Ceff=0$, while for $\Ceff>0, \etaesc<1$ (dotted blue lines) the optimized $\GP$ performance is achieved for a finite squeezing level $s_\GP>0$. In all the case studies, the optimized gain $G_\case$ either diverges or vanishes at finite transmissivity $T_{\rm min}^{(\case)}>0$, making Wigner negativity disappear. In both panels, the parameters $s_\case, G_\case$ are only plotted in the physically relevant domain $T_{\rm min}^{(\case)}\le T\le1$. (c) Log plot of Wigner negativity $|W^{(\case)}_{\rm min}|$ as a function of the channel losses, also reported in Fig.~2 of main text. In all figures we set the target amplitude $\alpha=5.$}\label{fig:S03-Parameters}
\end{figure*}

The most relevant scenario is conditional CV state preparation by qubit measurement in the $\bmsigma_{\! \rm z}$ basis $\{|g\rangle,|e\rangle\}$, that projects system $B$ to a cat-like superposition state. Without loss of generality, we consider atom projection onto $|e\rangle=(|+\rangle - |-\rangle)/\sqrt{2}$, that conditionally prepares $B$ into the odd superposition:
\begin{align}\label{eq:OddCat}
\rho_B^{(\case)}= \frac{1}{4 P_{e}^{(\case)}} \Bigg\{ D_B(\alpha) \rho_\case  D_B^\dagger(\alpha)  + D_B(-\alpha) \rho_\case  D_B^\dagger(-\alpha) - e^{-2 \Gamma_\case \alpha^2} \left(D_B(\alpha) \rho_\case  D_B^\dagger(-\alpha) + {\rm h.c.} \right)\Bigg\} \, ,
\end{align}
$P_{e}^{(\case)}=(1-e^{-2 \left(1+\Gamma_\case\right) \alpha^2})/2$ being the qubit detection probability, $\case=\SB,\GP$. For lossless channel and ideal $\CD$ gates, Eq.~(\ref{eq:OddCat}) reduces to the odd cat state $|\cat^{(-)}\rangle =(|\alpha\rangle-|-\alpha\rangle)/\sqrt{2(1-e^{-2\alpha^2})}$. We then decide to evaluate the quality of the nonlocal gates~(\ref{eq:NonLocalGate}) through Wigner negativity of~(\ref{eq:OddCat}).
To this aim, we optimize the free parameters of both $\case=\SB,\GP$ protocols, namely the input mediator squeezing $s=\langle x_M^2\rangle$ and the local QND gain $G$ in Fig.~\ref{fig:S01-Protocols}, to minimize the Wigner function 
\begin{align}
W^{(\case)}(x,y)&= \frac{1}{2\pi} \sum_{n=0}^{\infty} (-1)^n \, \left\langle n\right| \,D \left( \frac{x+iy}{2}\right) \, \rho_B^{(\case)} \, D^\dagger \left( \frac{x+iy}{2}\right) \left| n\right\rangle \nonumber \\[1ex]
&=\frac{1}{2 \left(1- e^{-2 \alpha ^2 (1+\Gamma_\case)}\right)} \left[ W_B(x+2 \alpha,y) +W_B(x-2 \alpha,y) -  2e^{- 2  \Gamma_\case \alpha ^2} \cos (2 \alpha  y) W_B(x,y)\right]
\end{align}
at the point $x=y=0$ where the target state $|\cat^{(-)}\rangle $ gets absolute minimum. In the former expression we introduced:
\begin{align}
W_B(x,y) = \frac{1}{2 \pi  \left(1+ V_x^{(\case)}\right)} \exp\left[-\frac{x^2}{2 \left(1+ V_x^{(\case)}\right)}-\frac{y^2}{2} \right] \, ,
\end{align}
corresponding to the Wigner function of the Gaussian bulk state $\rho_\case$.
Given these considerations, we evaluate:
\begin{align}
W^{(\case)}_{\rm min}= \min_{s, G} W^{(\case)}(0,0) \, ,
\end{align}
obtaining the optimized parameters $(s_\case, G_\case)$, reported in Fig.~\ref{fig:S03-Parameters}(a-b) as a function of the channel losses.

\begin{figure*}
\includegraphics[width=0.99\linewidth]{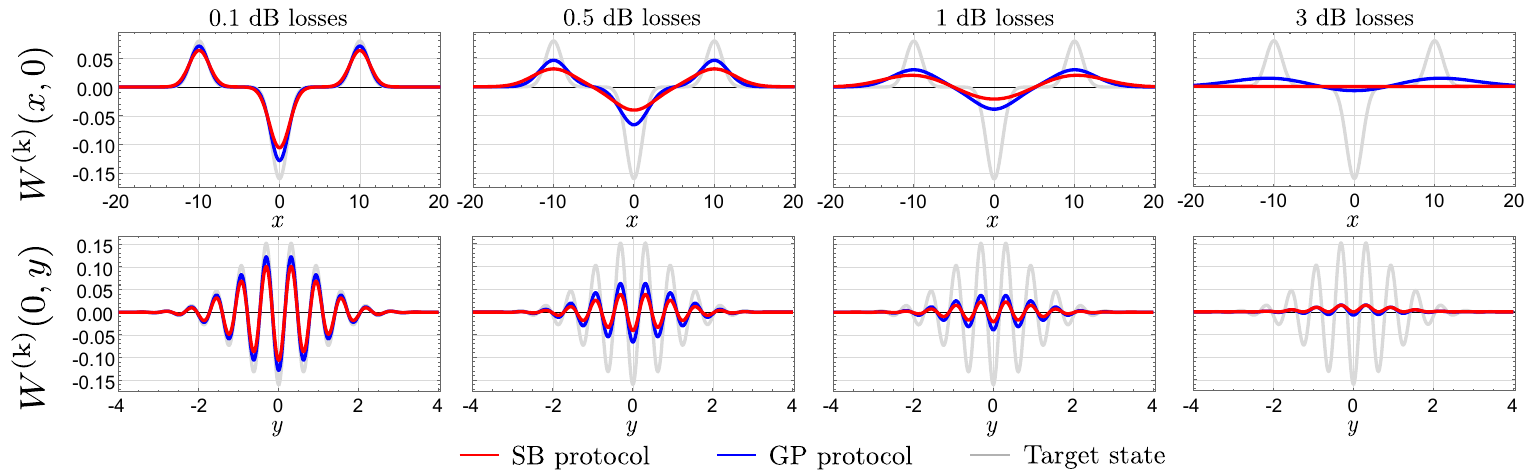}
\caption{Cuts of the Wigner function $W^{(\case)}(x,y)$ of state $\rho_B^{(\case)}$, $\case=\SB,\GP$, along the $x$ and $y$ axes of phase space. For $T\approx T_{\rm min}^{(\case)}$, the peaks in $W^{(\case)}(x,0)$ are flattened and $\rho_B^{(\case)}$ remains only $p_B$-sensitive, preserving oscillations of $W^{(\case)}(0,y)$, now confined in the Wigner-positive region. Here, we consider ideal $\CD$ gate realization and $\alpha=5$.
}\label{fig:S04-PhaseSpace}
\end{figure*}

For ideal $\CD$ gate realization, $\etaesc=1$ and $\Ceff=0$ (solid lines in Fig.~\ref{fig:S03-Parameters}), the optimal $\SB$ configuration is achieved for a finite squeezing level $s_\SB=(1-T)/T$, whereas the $\GP$ protocol reaches its maximum performance in the limit $s_\GP\to0$ of arbitrary large position-like squeezing, as ${\cal N}_p^{(\GP)}$ is independent of $p_M$. Conversely, the optimized QND gain $G_{\case}$ has been found numerically and depicted in Fig.~\ref{fig:S03-Parameters}(b): in both $\case=\SB,\GP$ schemes it is an increasing function of the channel losses that diverges at a finite transmissivity $T_{\rm min}^{(\case)}>0$, equal to $T_{\rm min}^{(\SB)}=1/2 \approx 3$ dB and $T_{\rm min}^{(\GP)}= (3-\sqrt{5})/2 \approx 4.2$ dB. Instead, in the opposite limit $1-T\ll 1$ we have $G_\SB \approx  [4 \alpha^2(1+e^{2 \alpha ^2}) /(4 \alpha ^2+e^{2 \alpha ^2}-1) ]^{1/4}$ and $G_\GP \approx \sqrt{2} G_\SB$. Accordingly, we find:
\begin{subequations}\label{eq:VarID}
\begin{align}
V_x^{(\SB)}=2G^2_\SB(1-T) \qquad \mbox{and} \qquad \Gamma_\SB=\frac{2(1-T)}{G^2_\SB} \, ,
\end{align}
\begin{align}
V_x^{(\GP)}=\frac{G^2_\GP(1-T)}{1+T}  <V_x^{(\SB)}\qquad \mbox{and} \qquad \Gamma_\GP=\frac{1-T^2}{T G^2_\GP} <\Gamma_\SB \, ,
\end{align}
\end{subequations}
proving $\GP$ to outperform $\SB$ for all $T\le 1$. The corresponding cuts of the Wigner function $W^{(\case)}(x,y)$ along the $x$ and $y$ phase-space directions are reported in Fig.~\ref{fig:S04-PhaseSpace}. In both schemes, the impact of the channel on $W^{(\case)}(x,y)$ is twofold. On the one hand, increasing the channel losses makes Wigner negativity decrease, see Fig.~\ref{fig:S03-Parameters}(c), as the QNG oscillations in $W^{(\case)}(0,y)$ are exponentially suppressed by the damping factor $\Gamma_\case$ of the quantum interference terms in Eq.~(\ref{eq:OddCat}). Simultaneously, the channel losses increase the noise component along quadrature $x_B$ thanks to the excess variance $V_x^{(\case)}$, thus progressively enlarging the Gaussian peaks in $W^{(\case)}(x,0)$. Indeed, the corresponding quadrature variances read:
\begin{align}\label{eq:<>}
\langle x_B^2 \rangle_\case &= 1+ V_x^{(\case)} + 2 \alpha ^2 \left[\coth \left(\alpha ^2(1+\Gamma_\case)\right) +1\right] \approx 1+ V_x^{(\case)} + 4 \alpha ^2 \quad \mbox{for $\alpha\gg 1$} \, , \nonumber  \\[2ex]
\langle p_B^2 \rangle_\case &= 1+2 \alpha ^2 \left[ \coth \left(\alpha ^2(1+\Gamma_\case)\right) -1\right] \approx 1  \quad \mbox{for $\alpha\gg 1$} \, ,
\end{align}
so that for large $\alpha$ the momentum-like fluctuations are maintained at shot-noise level, whereas the position-like variance is increased by the additional gate noise.
In particular, in the practically relevant limit $1-T \ll 1$ and $\alpha\gg 1$ we have:
\begin{align}\label{eq:Wcase}
W^{(\case)}_{\rm min} \approx\W0 + \lambda_\case \, \frac{\alpha (1-T)}{\pi}\, , \qquad \case=\SB,\GP \, ,
\end{align}
where $\W0=-1/2\pi$ is the Wigner minimum for the target state $|\cat^{(-)}\rangle$, $\lambda_\SB= 2$, $\lambda_\GP=1$, whereas fidelity $F^{(\case)}=\langle \cat^{(-)}|\rho_B^{(\case)}|\cat^{(-)}\rangle$ and purity $\mu^{(\case)}=\Tr[(\rho_B^{(\case)})^2]$ read:
\begin{align}\label{eq:FidelityExp}
F^{(\case)} \approx 1- \lambda_\case \alpha (1-T) \quad \mbox{and} \quad
\mu^{(\case)} \approx 1- 2 \lambda_\case \alpha (1-T)\,,
\end{align}
so that $\GP$ get a factor 2-slower decay rate w.r.t. $\SB$.

Eventually,  when $T\approx T_{\rm min}^{(\case)}$, the gain divergence $G_\case \to \infty$ implies $V_x^{(\case)} \to \infty$ and $\Gamma_\case\to 0$, which makes Wigner negativity vanish, see Fig.~\ref{fig:S03-Parameters}(c). In this limit, the output state becomes:
\begin{align}
\rho_B^{(\case)} \approx \frac{1}{2(1-e^{-2 \alpha^2}) } \Bigg\{ D_B(\alpha) \rho_\case  D_B^\dagger(\alpha)  + D_B(-\alpha) \rho_\case  D_B^\dagger(-\alpha) - \left(D_B(\alpha) \rho_\case  D_B^\dagger(-\alpha) + {\rm h.c.} \right) \Bigg\} \, ,
\end{align}
namely a balanced superposition of a displaced bulk state $\rho_\case$, where, though, $\rho_\case$ has infinite position-like variance. In turn, the Wigner function $W^{(\case)}(x,0)$ is flattened along the $x$ direction of phase-space, whilst oscillations of $W^{(\case)}(0,y)$, being consequence of the quantum superposition, are maintained even after $W^{(\case)}_{\rm min}$ vanishes, albeit confined in the Wigner-positive region, as shown in the last panel of  Fig.~\ref{fig:S04-PhaseSpace}.

\begin{figure*}
\includegraphics[width=0.8\linewidth]{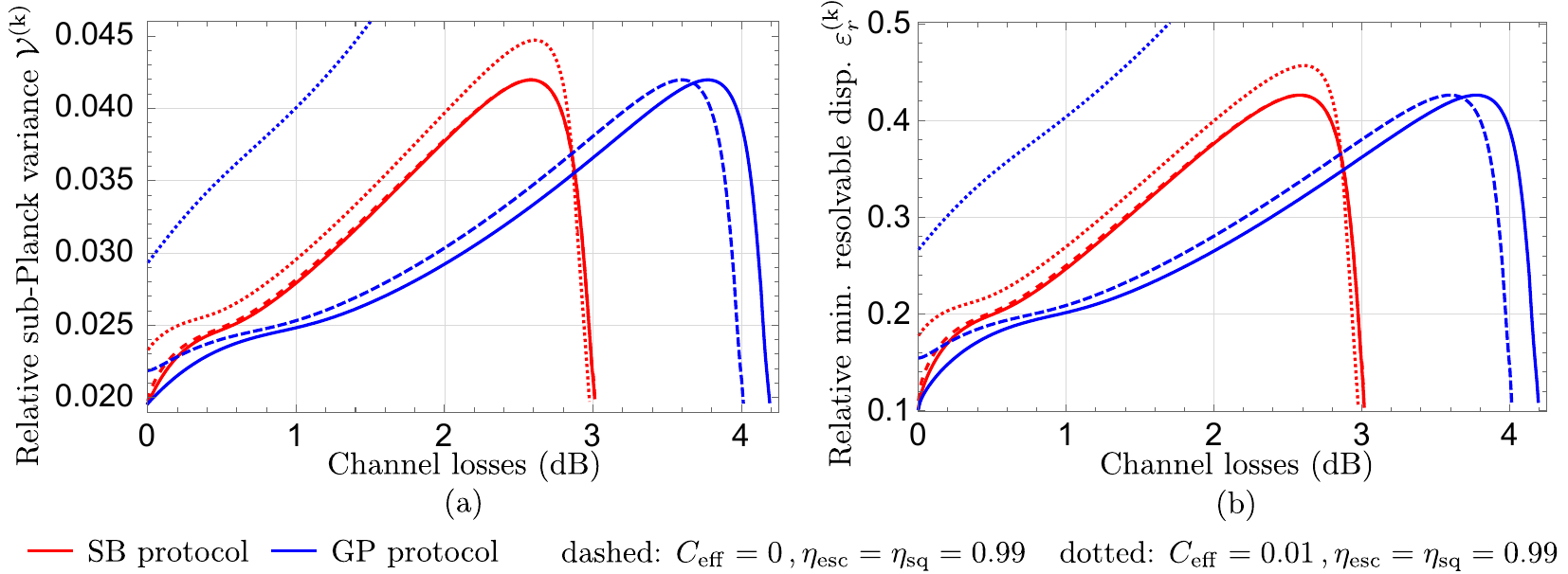}
\caption{(a) Relative sub-Planck variance variance ${\cal V}^{(\case)} $ and (b) minimum resolvable displacement $\epsilon_r^{(\case)}$ as a function of the channel losses for $\alpha=5$. Solid lines refer to ideal realization of the $\CD$ gate ($\Ceff=0, \etaesc=1$), while dashed and dotted ones correspond to cases $\Ceff=0, \etaesc<1$ and $\Ceff>0, \etaesc<1$, respectively. Lines are only plotted in the physically relevant domain $T_{\rm min}^{(\case)}\le T\le1$.
}\label{fig:S05-SubPlanck}
\end{figure*}

The different robustness of Wigner negativity and quantum interference to the losses suggests the evaluation of the sub-Planck structure of $\rho_B^{(\case)} $ as another relevant state quantifier.
As discussed in \cite{Moore2026}, sub-Planck variance is evaluated as:
\begin{align}
\VsP^{(\case)}= \frac{P_\case(y_{\rm max})}{|P_\case''(y_{\rm max})|} \, , \qquad \case=\SB,\GP \, ,
\end{align}
to be computed from the homodyne momentum distribution 
\begin{align}\label{eq:pBhom}
P_{\case}(y)=\int_\mathbb{R} dx \, W^{(\case)}(x,y) = \frac{e^{-y^2/2} }{\sqrt{2\pi}} \, \frac{1- e^{-2\Gamma_\case  \alpha ^2 }\cos (2 \alpha  y)}{1-e^{-2 \alpha ^2 \left(1+\Gamma_\case\right)} }
\end{align}
around its global maximum $y_{\rm max}$, and $P''(y)= d^2P(y)/dy^2$ being the second derivative. $\VsP^{(\case)}$ also corresponds to the distillable squeezing variance of state $\rho_B^{(\case)}$, namely the maximum amount of squeezing achievable after a universal distillation scheme by passive linear optics and quadrature detection, in the asymptotic limit of infinitely many copies of the input state \cite{DistSq}. Therefore it also provides a witness of nonclassicality whenever its value is below vacuum fluctuations, i.e. $\VsP^{(\case)}<1$ \cite{Hage2007,Marek2007, Fiurasek2025}.
Fig.~\ref{fig:S05-SubPlanck}(a) reports the relative squeezing variance in the sub-Planck structure:
\begin{align}
{\cal V}^{(\case)} = \frac{\VsP^{(\case)}}{\langle p_B^2\rangle_\case} \, , \qquad \case=\SB,\GP \, ,
\end{align}
namely the ratio between the variance of the sub-Planck structure and the width of its Gaussian envelope, corresponding to the variance of the momentum distribution $P_{\case}(y)$. Crucially, we note that $P_{\case}(y)$ is independent of $V_x^{(\case)}$, as it is only sensitive to quadrature $p_B$, which makes ${\cal V}^{(\case)}$ a non-monotonic function of the channel losses. For small losses, the damping factor $\Gamma_\case>0$ is nonzero, making ${\cal V}^{(\case)}$ increase, while for $T\approx T_{\rm min}^{(\case)}$, where $\Gamma_{\rm k} \to 0$, we observe revival of the momentum-sensitive features, such that ${\cal V}^{(\case)}$ decreases and re-approaches the target state value. In particular, for $\alpha\gg 1$, where $\langle p_B^2\rangle_\case \approx 1$, and small losses $1-T\ll 1$, we have:
\begin{align}\label{eq:SubPlanckExp}
{\cal V}^{(\case)} \approx \V0 +  \frac{\lambda_\case(1-T)}{4\alpha} \, ,
\end{align}
$\V0$ being the sub-Planck variance of the target odd cat state \cite{NotarnicolaCat}.
Analogous behavior is observed for the displacement sensitivity, quantified by the relative minimum resolvable momentum displacement, reported in Fig.~\ref{fig:S05-SubPlanck}(b):
\begin{align}
\epsilon_r^{(\case)} = \frac{\epsilon_{\rm min}^{(\case)} }{\epsilon_{\rm min}^{(\rm G)}} \, , \qquad \case=\SB,\GP \, ,
\end{align}
where $\epsilon_{\rm min}^{(\case)}=1/\sqrt{\mathbb{F}^{(\case)}}$ is the minimum resolvable displacement \cite{NotarnicolaCat, DispSensing_2002,DispSensing_2004, NotarnicolaKerr} associated with the classical Fisher information (CFI) of the $p_B$ homodyne probability~(\ref{eq:pBhom}):
\begin{align}
\mathbb{F}^{(\case)}&=\int_\mathbb{R} dy \, \frac{1}{p_\case(y+2\epsilon)} \left(\frac{d \,p_\case(y+2\epsilon)}{d\varepsilon}  \right)^2 \nonumber \\[1ex]
&= \frac{4}{1-e^{-2\alpha^2(1+\Gamma_\case)}}
\Bigg[ 1+4\alpha^2 -e^{-2\alpha^2(1+\Gamma_\case)} -4\alpha^2 \sqrt{1-e^{-4\Gamma_\case \alpha^2}} \left(1+2\sum_{n=1}^{\infty} z_\case^n \, e^{-2\alpha^2n^2}\right)
\Bigg]
\, ,
\end{align}
with $z_\case=e^{2\Gamma_\case\alpha^2}-\sqrt{e^{4\Gamma_\case\alpha^2}-1}$, while
\begin{align}
\epsilon_{\rm min}^{(\rm G)} = \frac{\sqrt{\langle p_B^2 \rangle}}{2} \approx \frac12 \quad \mbox{for $\alpha \gg 1$}
\end{align}
is the corresponding displacement sensitivity obtained for a Gaussian state with the momentum variance $\langle p_B^2 \rangle$ in~ Eq.~(\ref{eq:<>}).

The scenario changes when considering realistic implementation of the $\CD$ gates. In these conditions, we should distinguish the two cases of: (i) only nonzero cavity losses and negligible sponteous emission, i.e. $\etaesc < 1$, $\Ceff=0$, and (ii) both non-unit escape efficiency and nonzero effective cooperativity, $\etaesc < 1$, $\Ceff>0$. Now the noise variances $V_x^{(\case)}$ and $\Gamma_\case$ are computed from the noisy operators~(\ref{eq:NoiseSBreal}) and~(\ref{eq:NoiseGPreal}) with $\tau_b=1, \tau_c<1$ and  $\tau_b, \tau_c<1$ for (i) and (ii), respectively. Furthermore, we consider noisy squeezing preparation of the mediator, modeled as a pure squeezing operation followed by losses of equivalent transmissivity $\etasq\le 1$, such that $\langle x_M^2\rangle= \etasq s + 1-\etasq$ and $\langle p_M^2\rangle= \etasq/s + 1-\etasq$ \cite{NotarnicolaOPO, NotarnicolaAmp}.

We start by addressing case (i), whose optimized parameters $s_\case, G_\case$ are depicted as dashed lines in Fig.~\ref{fig:S03-Parameters}(a-b). For the $\SB$ protocol, the optimized squeezed amount is now $s_\SB > (1-T)/T$, as the reduced efficiency $\etasq<1$ introduces thermal noise in the mediator state, while the QND gain $G_\SB$ maintains similar behavior to the ideal case, still diverging at $T_{\rm min}^{(\SB)} =1/2$.
Therefore, the maximum tolerable $3$ dB losses for the Wigner negativity survival are preserved even in the presence of noisy mediator squeezing and non-unit cavity escape efficiency. The behavior for small losses $1-T\ll1$ is also changed to $s_\SB \approx c_s \sqrt{(1-T)/T}$ and $G_\SB \approx c_G (1-T)^{1/4}$, with $c_s = \sqrt{1+\etasq (3-4 \etaesc)}$ and $c_G= [4 \alpha^2(1+e^{2 \alpha ^2}) /c_S^2(4 \alpha ^2+e^{2 \alpha ^2}-1) ]^{1/4}$. The corresponding noise variances then read:
\begin{align}\label{eq:NoiseSBeta}
V_x^{(\SB)}&=G^2_\SB \left\{ T \left[4 \etaesc(1-\etaesc) +(2 \etaesc-1)^2 (\etasq s_\SB+1-\etasq)\right]+1-T \right\} \,, \nonumber \\[2ex]
\Gamma_\SB&=\frac{1-T}{G^2_\SB} \left\{1+\frac{(1-T)}{T} \left[4 \etaesc(1-\etaesc)+(2 \etaesc-1)^2 \left(\frac{\etasq}{s_\SB}+1-\etasq\right)\right] \right\} \, ,
\end{align}
with
\begin{align}
W^{(\SB)}_{\rm min} &\approx \W0 + \frac{\alpha}{\pi} \sqrt{(1-T) \left(1-\etasq(4 \etaesc-3)\right)}  + \frac{(1-T) \alpha}{\pi} \Bigg\{ \etasq(4 \etaesc -3) \nonumber \\[1ex]
& \hspace{3cm}+ \frac{3\alpha}{4} \frac{16 \etaesc^2 \etasq^2-8 \etaesc \left(3 \etasq^2+1\right)+9 \etasq^2-2 \etasq+9}{ \etasq(4 \etaesc-3)-1}\Bigg\}
\end{align}
for $\alpha\gg1$ and $1-T, 1-\etaesc, 1-\etasq \ll 1$.
On the other hand, the $\GP$ scheme remains independent of quadrature $p_M$ and the optimal configuration is again achieved for large position squeezing $s_\GP\to 0$, which makes the protocol insensitive to $\etasq$, unlike $\SB$. However, the optimized gain $G_\GP$ diverges at $T_{\rm min}^{(\GP)} > (3-\sqrt{5})/2$, see Fig.~\ref{fig:S03-Parameters}(b), reducing robustness of Wigner negativity for large losses, whereas we still have $G_\GP \approx  [16 \alpha^2(1+e^{2 \alpha ^2}) /(4 \alpha ^2+e^{2 \alpha ^2}-1) ]^{1/4}$ for $1-T\ll 1$. The non-unit escape efficiency $\etaesc <1$ also degrades the QNG features of $\rho_B^{(\GP)}$ at $T=1$, making the advantage of the $\GP$ scheme over $\SB$ vanish for $1-T \ll 1$. Now, we have:
\begin{align}\label{eq:NoiseGPeta}
V_x^{(\GP)}&= \frac{G^2_\GP}{\left[(2 \etaesc-1)^2 T^2-1\right]^2} \, \Big\{ 1- (2 \etaesc-1)^4 T^4-2 \left(8 \etaesc^4-16 \etaesc^3  +8 \etaesc^2-1\right) (2 \etaesc-1)^2 T^3 \nonumber \\
& \hspace{6cm}-8 (1-\etaesc) \etaesc(2 \etaesc-1)^2 T^2-2 (2 \etaesc-1)^2 T\Big\} \,\nonumber \\[2ex]
& \hspace{4cm} \Gamma_\GP=\frac{1-(2 \etaesc-1)^4 T^2}{(2\etaesc-1)^2 T G^2_\GP}\, ,
\end{align}
and
\begin{align}
W^{(\GP)}_{\rm min} &\approx \W0 + \frac{4 \alpha (1-\etaesc)}{\pi} + \frac{(1-T) \alpha \left(1-12 \alpha  (1-\etaesc)\right)}{\pi}
\end{align}
for $\alpha\gg1$ and $1-T, 1-\etaesc \ll 1$.
Analogous considerations hold for the fidelity with the odd-cat state $F^{(\case)}$ , purity $\mu^{(\case)}$ and sub-Planck variance ${\cal V}^{(\case)}$ [see Fig.~\ref{fig:S05-SubPlanck}(a)], that for $\alpha\gg1$ and $1-T, 1-\etaesc , 1-\etasq \ll 1$ read:
\begin{align}
F^{(\SB)} &\approx 1-\frac{ \alpha  \sqrt{1-T} \left(1-(2 \etaesc-1) \etasq\right)}{\sqrt{1-\etasq}}  - \alpha (1-T) \Big[\etasq(4 \etaesc-3)-\frac{7\alpha}{8} \left(1-\etasq(4 \etaesc-3) \right) \Big] \,,  \nonumber \\[2ex]
\mu^{(\SB)} &\approx 1-\frac{ 2\alpha  \sqrt{1-T} \left(1-(2 \etaesc-1) \etasq\right)}{\sqrt{1-\etasq}}  - 2\alpha (1-T) \Big[\etasq(4 \etaesc-3)-\frac{7\alpha}{4} \left(1-\etasq(4 \etaesc-3) \right) \Big] \,, \nonumber \\[2ex]
{\cal V}^{(\SB)} & \approx \V0 + \frac{\sqrt{1-T}\left(-4 \etaesc (\etasq+1)+3 \etasq+5\right)}{16 \alpha  \sqrt{1-\etaesc} }  + \frac{1-T}{4\alpha} \left[ 1- \frac{\left(1+2 \alpha-\alpha ^2\right) \left(1- \etasq(4 \etaesc-3)\right)}{2 \alpha}\right]
\end{align}
for the $\SB$ scheme, and:
\begin{align}
F^{(\GP)} &\approx 1- 4 \alpha  (1-\etaesc) -\alpha  (1-T) \left(1-7 \alpha  (1-\etaesc) \right) \,,  \nonumber \\[1ex]
\mu^{(\GP)} &\approx 1- 8 \alpha  (1-\etaesc) -2\alpha  (1-T) \left(1-14 \alpha  (1-\etaesc) \right) \,, \nonumber \\[1ex]
{\cal V}^{(\GP)} & \approx \V0 + \frac{1-\etaesc}{\alpha}  + \frac{1-T}{4\alpha} \left[1+ 4\alpha (1-\etaesc)\left(1-\frac{3}{2 \alpha ^2}\right)\right]
\end{align}
for the $\GP$ protocol.

To conclude, we pass to the fully noisy case (ii), $\etaesc<1, \Ceff>0$, reported as dotted lines in Fig.~\ref{fig:S03-Parameters}, where also nonzero spontaneous emission from the atom is considered. In these conditions, both the $\case= \SB,\GP$ protocols reduce the maximum tolerable loss limit $T_{\rm min}^{(\case)}$ w.r.t. case (i), albeit with different implications. For $\SB$, the optimized mediator squeezing is further lowered and the QND gain $G_\SB$ diverges at $T_{\rm min}^{(\SB)}>1/2$, thus reducing the $3$ dB loss limit for the Wigner negativity [Fig.~\ref{fig:S03-Parameters}(c)] and the sub-Planck revival (Fig.~\ref{fig:S05-SubPlanck}). More detrimental consequences are observed in the $\GP$ protocol, that now depends on both the mediator quadratures $x_M,p_M$. Crucially, this implies the optimal squeezing level $s_\GP$ to be finite, see Fig.~\ref{fig:S03-Parameters}(a). Moreover, unlike case (i), it is now the squeezing amount $s_\GP$ who diverges at $T_{\rm min}^{(\GP)}>(3-\sqrt{5})/2$, while $G_\GP\to 0$, so that for $T\approx T_{\rm min}^{(\GP)}$ we have $\Gamma_\GP\to \infty$ and the output state $\rho_B^{(\GP)}$ loses both Wigner negativity and sub-Planck features. As shown in Fig.~\ref{fig:S05-SubPlanck}, ${\cal V}^{(\GP)}$ and $\epsilon_r^{(\GP)}$ now become monotonically increasing functions of the channel losses.

\subsection{Remote qubit state preparation by CV homodyne measurement}\label{sec:QubitState}

\begin{figure*}
\includegraphics[width=0.99\linewidth]{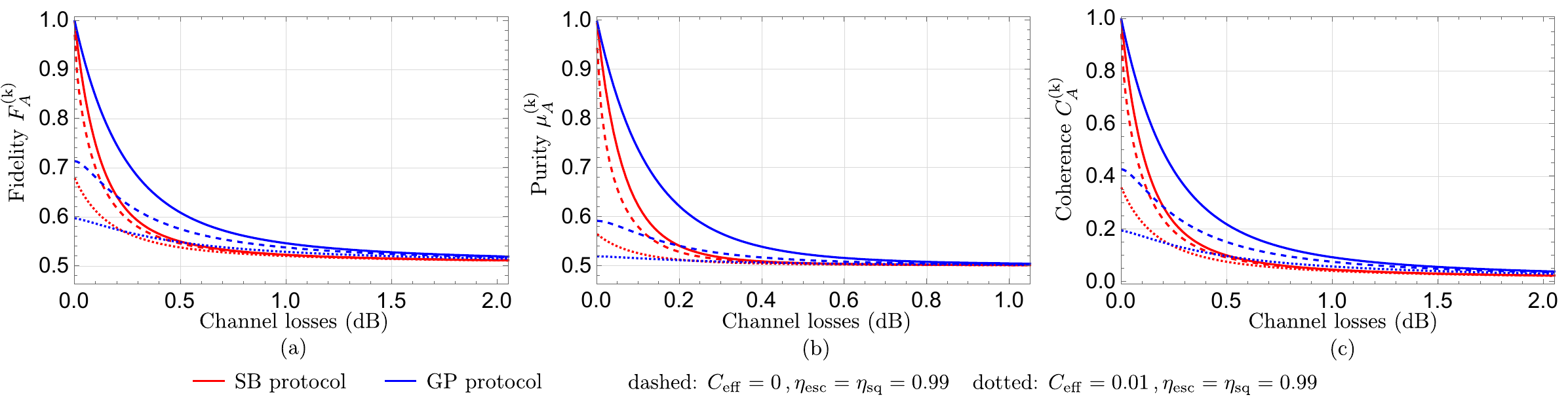}
\caption{(a) Fidelity $F_A^{(\case)}$, (b) purity $\mu_A^{(\case)}$ and (c) coherence $C_A^{(\case)}$ of the remotely prepared qubit state $\rho_A^{(\case)}$, $\case=\SB,\GP$, as a function of the channel losses. Solid lines refer to ideal realization of the $\CD$ gate ($\Ceff=0, \etaesc=1$), while dashed and dotted ones correspond to cases $\Ceff=0, \etaesc<1$ and $\Ceff>0, \etaesc<1$, respectively. All quantities are computed from the optimized gate parameters $s_\case, G_\case$, derived in Sec.~\ref{sec:CatState}, for the target amplitude $\alpha=2.$}\label{fig:S06-RemoteQubit}
\end{figure*}

We now address the opposite case of remote qubit state preparation, conditionally prepared by measurements on the CV subsystem $B$. We perform homodyne detection of quadrature $x_B$, corresponding to projection to the eigenbasis $\{|x\rangle_B\}$, with $|x\rangle_B=e^{-x^2/2}/\pi^{1/4} \sum_{n} H_n(x)/\sqrt{2^n n!}  \, |n\rangle$ and $H_n(x)$ being the $n$-th Hermite polynomial \cite{Olivares2021, NotarnicolaKerr}, projecting state~(\ref{eq:NonLocalBipartiteState}) to:
\begin{align}\label{eq:QubitState}
\rho_A^{(\case)}(x) &= \frac{1}{p_{ \alpha, \alpha} (x)+p_{ -\alpha, -\alpha} (x)} \Bigg\{  p_{\alpha,\alpha} (x) \, |+\rangle\langle +| + p_{-\alpha,-\alpha} (x)\,  |-\rangle\langle -|  \nonumber \\
&\hspace{6cm} + e^{-2 \Gamma_\case \alpha^2} \Big( p_{\alpha,-\alpha} (x) \,  |+\rangle\langle -| + p_{-\alpha,\alpha} (x) \, |-\rangle\langle +| \Big)\Bigg\}  \nonumber \\[1ex]
&= \frac{1}{e^{-\frac{(x-2\alpha)^2}{2[1+V_x^{(\case)}]}} + e^{-\frac{(x+2\alpha)^2}{2[1+V_x^{(\case)}]}} } \Bigg\{  e^{-\frac{(x-2\alpha)^2}{2[1+V_x^{(\case)}]}} \, |+\rangle\langle +|  + e^{-\frac{(x+2\alpha)^2}{2[1+V_x^{(\case)}]}} \, |-\rangle\langle -| \nonumber \\
&\hspace{6cm} + e^{-2 \alpha^2 (1+ \Gamma_\case) -\frac{x^2}{2[1+V_x^{(\case)}]}} \Big( |+\rangle\langle -| + |-\rangle\langle +| \Big)\Bigg\} \, ,
\end{align}
for the $\case=\SB,\GP$ protocols, where
\begin{align}
p_{\alpha,\beta} (x) = {}_B\langle x | D_B(\alpha) \, \rho_\case \, D_B^\dagger (\beta) |x\rangle_B  = \frac{ e^{-\frac{(\alpha-\beta)^2}{2} } \, e^{- \frac{(x-\alpha-\beta)^2}{2[1+V_x^{(\case)}]}} }{\sqrt{2\pi [1+V_x^{(\case)}]} } \, .
\end{align}
In particular, if outcome $x=0$ is retrieved, we obtain the qubit superposition
\begin{align}\label{eq:QubitState0}
\rho_A^{(\case)}\equiv \rho_A^{(\case)}(x=0)=\frac12 \Bigg\{  |+\rangle\langle +|  +  |-\rangle\langle -| + e^{-2 \alpha^2 \left(\Gamma_\case + \frac{V_x^{(\case)}}{1+V_x^{(\case)} } \right) } \Big( |+\rangle\langle -| + |-\rangle\langle +| \Big)\Bigg\} \, ,
\end{align}
that for lossless channel and ideal $\CD$ gates reduces to state $|g\rangle= (|+\rangle + |-\rangle)/\sqrt{2}$. We can then evaluate quality of the remote state preparation by assessing the quantum features of $\rho_A^{(\case)}$, where, for consistency, the noise variances $V_x^{(\case)}$ and $\Gamma_\case$ are computed from the gate parameters $s_\case, G_\case$ previously optimized in Sec.~\ref{sec:CatState} and shown in Fig.~\ref{fig:S03-Parameters}(a-b).

As figures of merit, we consider fidelity with the target superposition state:
\begin{align}
F_A^{(\case)}= \langle g |\rho_A^{(\case)}  |g\rangle = \frac{1+ e^{- \alpha^2 \left(\Gamma_\case + \frac{V_x^{(\case)}}{1+V_x^{(\case)}} \right)} }{2}\, ,
\end{align}
purity:
\begin{align}
\mu_A^{(\case)}= \Tr \left[ \left(\rho_A^{(\case)}\right)^2 \right] =  \frac{1+ e^{- 2\alpha^2 \left(\Gamma_\case + \frac{V_x^{(\case)}}{1+V_x^{(\case)}} \right)} }{2}\, ,
\end{align}
and quantum coherence in the $\{|\pm\rangle\}$ basis measured via the $\ell_1$-norm \cite{Coherence1, Coherence2}:
\begin{align}
C_A^{(\case)}= \sum_{j\ne k} \left| \langle j | \rho_A^{(\case)} |k \rangle \right| = e^{-\alpha^2 \left(\Gamma_\case + \frac{V_x^{(\case)}}{1+V_x^{(\case)} } \right) } \, ,
\end{align}
plotted in Fig.~\ref{fig:S06-RemoteQubit}(a),(b),(c), respectively, as a function of the channel losses for ideal and realistic realization of the $\CD$ gates.

In both the scenarios, all quantities are exponentially decreasing with the channel losses, with coherence $C_A^{(\case)} \approx e^{-\alpha^2}$ in the limit $T\to T_{\rm min}^{(\case)}$ for both $\case=\SB,\GP$ protocols, being independent of the values of cavity escape efficiency and effective cooperativity, and consequently $F_A^{(\case)} \approx (1+e^{-\alpha^2})/2$ and $\mu_A^{(\case)} \approx (1+e^{-2\alpha^2})/2$. Accordingly, for large $\alpha\gg1$, $C_A^{(\case)}$ vanishes and $\rho_A^{(\case)}$ approaches the maximally mixed state $\rho_A^{(\case)} \approx (|+\rangle\langle +| + |-\rangle\langle -|)/2$.
On the other hand, different scalings are observed in the small loss regime $1-T\ll 1$. For ideal $\CD$ gates, $\etaesc=1,\Ceff=0$ (solid lines in Fig.~\ref{fig:S06-RemoteQubit}), the noise variances~(\ref{eq:VarID}) imply:
\begin{align}
F_A^{(\case)} &\approx  1- \frac{\lambda_\case}{4} (1-T)  \alpha  \left(1+4 \alpha ^2\right)  \,, \nonumber \\[1ex]
C_A^{(\case)} &\approx \mu_A^{(\case)} \approx 1- \frac{\lambda_\case}{2} (1-T) \alpha  \left(1+4 \alpha ^2\right) \qquad \mbox{for $\alpha\gg1$ and $1-T\ll 1$} \, ,
\end{align}
with $\lambda_\SB= 2$ and $\lambda_\GP=1$, thus confirming the factor-2 slower decay rate of the $\GP$ scheme.
This advantage is again lost for realistic $\CD$ gates. In the presence of the sole cavity leakages and negligible spontaneous emission, $\etaesc<1, \Ceff=0$, the noise variances are reported in Eq.s~(\ref{eq:NoiseSBeta}) and~(\ref{eq:NoiseGPeta}), and for $\alpha\gg1$ and $1-T, 1-\etaesc , 1-\etasq \ll 1$ we have:
\begin{align}
F_A^{(\SB)} &\approx  1- \sqrt{1-T} \, \frac{ \alpha  \left(1+4 \alpha ^2\right) \left[\etasq(2\etaesc-1)-1 \right]}{4 \sqrt{1-\etasq}} \nonumber \\[0.5ex]
& \hspace{3cm}- \frac{(1-T)\alpha}{4} \Bigg\{ 1+4 \alpha ^2  -f_1(\alpha) (1-\etaesc) \etasq -\frac{f_1(\alpha)(1-\etasq)}{4}\Bigg\} \,, \nonumber \\[2ex]
\mu_A^{(\SB)} &\approx 1- \sqrt{1-T} \, \frac{ \alpha  \left(1+4 \alpha ^2\right) \left[\etasq(2\etaesc-1)-1 \right]}{2 \sqrt{1-\etasq}}  \nonumber \\[0.5ex]
& \hspace{3cm}- \frac{(1-T)\alpha}{2}  \Bigg\{ 1+ 4 \alpha ^2 -2 \alpha  f_2(\alpha)  (1-\etaesc) \etasq -\frac{f_2(\alpha)(1-\etasq)}{2} \Bigg\} \, , \nonumber \\[2ex]
C_A^{(\SB)} &\approx 1- \sqrt{1-T} \, \frac{ \alpha  \left(1+4 \alpha ^2\right) \left[\etasq(2\etaesc-1)-1 \right]}{2 \sqrt{1-\etasq}} \nonumber \\[0.5ex]
& \hspace{3cm}  - \frac{(1-T)\alpha}{2} \Bigg\{ 1+4 \alpha ^2 -f_1(\alpha) (1-\etaesc) \etasq -\frac{f_1(\alpha)(1-\etasq)}{4}\Bigg\} 
\end{align}
for the $\SB$ protocol, with $f_1(\alpha)=16 \alpha ^5+40 \alpha ^3+16 \alpha ^2+\alpha +4$, $f_2(\alpha)=16 \alpha ^5+24 \alpha ^3+8 \alpha ^2+\alpha +2$, whilst:
\begin{align}
F_A^{(\GP)} &\approx 1 -(1-\etaesc) \alpha  \left(1+4 \alpha ^2\right)-\frac{\alpha  (1-T)}{4} \left[(1+4 \alpha ^2) -2 \alpha(1-\etaesc) (1+40 \alpha ^2+16 \alpha ^4) \right]\,, \nonumber \\[1ex]
\mu_A^{(\GP)} &\approx 1 -2 (1-\etaesc) \alpha  \left(1+4 \alpha ^2\right)-\frac{\alpha  (1-T)}{2} \left[(1+4 \alpha ^2) -4 \alpha(1-\etaesc) (1+24 \alpha ^2+16 \alpha ^4)\right]\, , \nonumber \\[1ex] 
C_A^{(\GP)} & \approx 1 -2(1-\etaesc) \alpha  \left(1+4 \alpha ^2\right)-\frac{\alpha  (1-T)}{2} \left[(1+4 \alpha ^2) -2 \alpha(1-\etaesc) (1+40 \alpha ^2+16 \alpha ^4)\right]
\end{align}
for the $\GP$ scheme. Unlike the $\SB$ case, the $\GP$ fidelity, purity and coherence are smaller than $1$ even for $T=1$, making $\SB$ outperform $\GP$ in the $1-T\ll 1$  regime, see dotted lines of Fig.~\ref{fig:S06-RemoteQubit}. Nevertheless, the $\GP$ curves decay slowlier, so that when increasing losses we observe a crossing and, eventually, the $\GP$ advantage over $\SB$ is restored. Analogous behavior is observed also in the presence of nonzero effective cooperativity $\Ceff>0$ (dotted lines in Fig.~\ref{fig:S06-RemoteQubit}), that further degrades the performance of both protocols, as expected.

\section{Entanglement-based and Bell-measurement protocols}\label{sec:EBBM}

\begin{figure}
\includegraphics[width=0.55\linewidth]{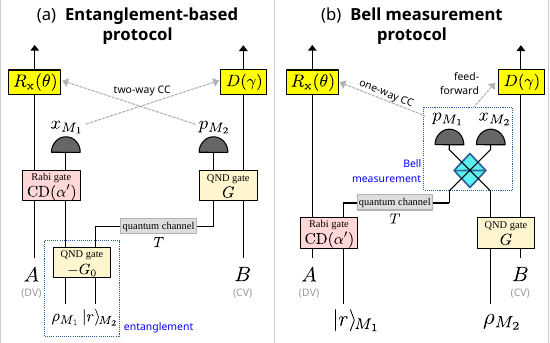}
\caption{Schematic representations of the (a) entanglement-based ($\EB$) and (b) Bell measurement ($\BM$) protocols. The $\EB$ scheme benefits from entanglement pre-sharing, making it suitable for entanglement distillation schemes \cite{EntanglementDist1,EntanglementDist2} at the additional cost of using a two-way communication channel w.r.t. the $\SB$, see Fig.~\ref{fig:S01-Protocols}(a), which can actually be one physical channel used in both directions. Conversely, the $\BM$ topology 
has the advantage of locally pre-storing states on both $A$ and $B$ sides, which can be used thereafter for either local and nonlocal computation. In light of this, both gates $\CD(\alpha')$ and $U_{M_2 B}(G)$ may be part of more complex local operations before the nonlocal Rabi gate is implemented.}\label{fig:S07-OtherProtocols}
\end{figure}

As briefly presented in the main text, the $\SB$ scheme admits two equivalent topologies, namely the entanglement-based ($\EB$) and Bell measurement ($\BM$) protocols, schematized in Fig.~\ref{fig:S07-OtherProtocols}(a) and (b), respectively. In this Section, we present both those schemes in detail, and discuss their equivalence to $\SB$ in the limit of large offline squeezing of mediator $M_{1(2)}$, respectively. Without loss of generality, we present the analysis for the ideal $\CD$ gate realization~(\ref{eq:CDGate}): results are straightforwardly extensible to the realistic implementation discussed in Sec.~\ref{sec:GateConstr}. 

We start with the $\EB$ scheme in Fig.~\ref{fig:S07-OtherProtocols}(a), where Alice ($A$) and Bob ($B$) first share an entangled resource state created from two squeezed mediators $M_{1(2)}$. Ideally, $M_2$ should be prepared in a pure-squeezed state $|r\rangle_{M_2}=S(r)|0\rangle_{M_2}$ as for the ideal $\SB$ scheme in Fig.~\ref{fig:S01-Protocols}(a), while $M_1$ might be in a mixed state $\rho_{M_1}$, being squeezed in the momentum quadrature, $\langle p_{M_1}^2 \rangle <1$. States $\rho_{M_1}$ and $|r\rangle_{M_2}$ are then entangled by QND gate $U_{M_1 M_2}(-G_0)$ of gain $-G_0<0$, where $G_0>0$ provides a further free parameter. The resource state is then priory distributed between $A$ and $B$ through the quantum channel of transmissitivity $T\le 1$.
Thereafter, on their own branch $A$ and $B$ implement gates $\CD(\alpha')$, $\alpha'=\alpha/G_0 G \sqrt{T} \ge 0$ and $U_{M_2 B}(G)$, $G\ge0$, respectively, followed by homodynes of $x_{M_1}$ and $p_{M_2}$. After two-way classical communication of the outcomes $\bar{x},\bar{p}$, qubit rotation $R_{ \rm x}(\theta)=e^{-i \theta \bmsigma_{\! \rm x}/2}$ of angle $\theta=-2\alpha \bar{p}/G$ and oscillator displacement $D_B(\gamma)$, $\gamma= G_0 G \bar{x}/2$, are performed. 
Eventually, the resulting nonlocal gate takes the same structure~(\ref{eq:NonLocalGate}), albeit with the noise operators:
\begin{align}\label{eq:NoiseEB}
{\cal N}_x^{(\EB)} &= G  \left( \sqrt{T} x_{M_2} + \sqrt{1-T} x_\ch \right)  \equiv {\cal N}_x^{(\SB)} \, , \nonumber \\[1ex]
{\cal N}_p^{(\EB)}&= \frac{\sqrt{1-T}}{G} \left( \sqrt{\frac{1-T}{T}} p_{M_2} -p_\ch \right) + \frac{p_{M_1}}{G_0 \sqrt{T}} \equiv {\cal N}_p^{(\SB)} +\frac{p_{M_1}}{G_0 \sqrt{T}}   \, .
\end{align}
That is, ${\cal N}_{x(p)}^{(\EB)}$ reproduce the $\SB$ case~(\ref{eq:NoiseSB}), provided the correspondence between the $\SB$ mediator $M$ and $M_2$, plus a further excess term proportional to $p_{M_1}$. The $\EB$ scheme then yields same performance as the $\SB$ one in the limit $\langle p_{M_1}^2\rangle/G_0^2 T \ll 1$, that might be achieved by either large resource entangling gain $G_0\gg1$ or large momentum squeezing $\langle p_{M_1}^2\rangle\ll 1$.
The corresponding Wigner negativity for remote cat-state preparation then becomes:
\begin{align}
W^{(\EB)}_{\rm min} \approx W^{(\SB)}_{\rm min} +\frac{\alpha \left(1-4 \alpha  (1-T) \right) }{2 \pi  G_0^2}  \langle p_{M_1}^2\rangle\quad \mbox{for $ \langle p_{M_1}^2\rangle, 1-T\ll1$ and $\alpha \gg 1$} \, ,
\end{align}
with the $W^{(\SB)}_{\rm min}$ in~(\ref{eq:Wcase}), while fidelity, purity and sub-Planck variance for $ \langle p_{M_1}^2\rangle, 1-T\ll1$ and $\alpha \gg 1$ scale as:
\begin{align}
F^{(\EB)} &\approx F^{(\SB)}-\frac{\alpha \left(1-3 \alpha  (1-T) \right) }{2  G_0^2}  \langle p_{M_1}^2\rangle \,, \nonumber \\[.5ex]
\mu^{(\EB)} &\approx \mu^{(\SB)} -\frac{\alpha \left(1-6 \alpha  (1-T) \right) }{ G_0^2}  \langle p_{M_1}^2\rangle \,, \nonumber \\[.5ex]
{\cal V}^{(\EB)} &\approx {\cal V}^{(\SB)} + \frac{1+2 \alpha  (1-T)}{4 \alpha G_0^2}  \langle p_{M_1}^2\rangle \, ,
\end{align}
with the corresponding $\SB$ quantities in Eq.~(\ref{eq:FidelityExp}) and~(\ref{eq:SubPlanckExp}), respectively.

Conversely, the $\BM$ protocol in Fig.~\ref{fig:S07-OtherProtocols}(b) provides a complementary topology, that replaces the prior entangled-state distribution with online entanglement generation by Bell measurement and only one-way classical communication. Now, $A$ and $B$ first perform gates $\CD(\alpha')$, $\alpha'=\alpha/ G \sqrt{T} \ge 0$ and $U_{M_2 B}(G)$, $G\ge0$, with mediators $M_1$, excited in the pure-squeezed vacuum $|r\rangle_{M_1}=S(r)|0\rangle_{M_1}$, and $M_2$, prepared in a (possibly mixed) momentum-squeezed state $\rho_{M_2}$ with $\langle p_{M_2}^2 \rangle <1$. Then, mediator $M_1$ is transmitted to $B$ through the channel, and subsequently entangled to $M_2$ by CV Bell measurement, realized with a balanced beam splitter and homodynes of $p_{M_1}$ and $x_{M_2}$. 
The measurement outcomes $\bar{x},\bar{p}$ are finally exploited to implement rotation $R_{ \rm x}(\theta)=e^{-i \theta \bmsigma_{\! \rm x}/2}$ of angle $\theta=-2^{3/2}\alpha \bar{p}/G$ and displacement $D_B(\gamma)$, $\gamma= G \bar{x}/\sqrt{2}$, on $A$ and $B$, respectively.
The final gate again takes the form~(\ref{eq:NonLocalGate}), with:
\begin{align}\label{eq:NoiseBM}
{\cal N}_x^{(\BM)} &= G  \left( \sqrt{T} x_{M_1} + \sqrt{1-T} x_\ch \right)  \equiv {\cal N}_x^{(\SB)} \, , \nonumber \\[1ex]
{\cal N}_p^{(\BM)}&= \frac{\sqrt{1-T}}{G} \left( \sqrt{\frac{1-T}{T}} p_{M_1} -p_\ch \right) - \frac{p_{M_2}}{G} \equiv {\cal N}_p^{(\SB)}- \frac{p_{M_2}}{G}  \, ,
\end{align}
now equivalent to $\SB$ with the identification $M\to M_1$ in the limit of large $M_2$ momentum squeezing $\langle p_{M_2}^2\rangle\ll 1$. The corresponding state quantifiers for $ \langle p_{M_2}^2\rangle, 1-T\ll1$ and $\alpha \gg 1$ are found as:
\begin{align}
W^{(\BM)}_{\rm min} &\approx W^{(\SB)}_{\rm min} +\frac{\alpha \left(1-4 \alpha  (1-T) \right) }{2 \pi}  \langle p_{M_2}^2\rangle \,, \nonumber \\[.5ex]
F^{(\BM)} &\approx F^{(\SB)}-\frac{\alpha \left(1-3 \alpha  (1-T) \right) }{2}  \langle p_{M_2}^2\rangle \,, \nonumber \\[.5ex]
\mu^{(\BM)} &\approx \mu^{(\SB)} - \alpha \left(1-6 \alpha  (1-T) \right)  \langle p_{M_2}^2\rangle \,, \nonumber \\[.5ex]
{\cal V}^{(\BM)} &\approx {\cal V}^{(\SB)} + \frac{1+2 \alpha  (1-T)}{4 \alpha}  \langle p_{M_2}^2\rangle \, .
\end{align}


\bibliography{BiblioHybrid.bib}